\pdfoutput=1
\documentclass[journal]{IEEEtran}
\usepackage{cite}
\usepackage{amsmath,amssymb,amsfonts}
\usepackage{graphicx}
\usepackage{textcomp}
\usepackage{booktabs}
\usepackage{array}
\usepackage{url}
\usepackage[hidelinks]{hyperref}
\def\tightlist{\itemsep1pt\parskip0pt\parsep0pt}
\newcommand{\pandocbounded}[1]{%
  \begin{center}
    \makebox[\linewidth][c]{#1}%
  \end{center}
} 
\renewenvironment{description}%
  {\begin{list}{}{\setlength{\leftmargin}{1.5em}\setlength{\labelwidth}{0pt}%
    \setlength{\labelsep}{0.5em}\setlength{\itemindent}{-1.5em}%
    \setlength{\itemsep}{2pt}\setlength{\parsep}{0pt}\setlength{\topsep}{3pt}%
    }}%
  {\end{list}}

\begin{document}
\title{Verifiable Criteria Evaluation in Certificate Issuance: Design and Implementation with a zkVM}
\author{Ryosuke Abe, Rintaro Inagaki, and Shigeya Suzuki%
\thanks{This work has been submitted to the Journal of Information Processing (JIP), Information Processing Society of Japan (IPSJ), for possible publication.}%
\thanks{This work was supported in part by JSPS KAKENHI Grant Number 26K21398.}%
\thanks{Ryosuke Abe is with the Center for Information Infrastructure, Japan Advanced Institute of Science and Technology, Ishikawa, Japan (e-mail: ryosuke@jaist.ac.jp).}%
\thanks{Rintaro Inagaki is with the Faculty of Environment and Information Studies, Keio University, Kanagawa, Japan.}%
\thanks{Shigeya Suzuki is with the Global Research Institute, Keio University, Tokyo, Japan.}%
\thanks{Corresponding author: Ryosuke Abe.}}
\markboth{Abe \MakeLowercase{\textit{et al.}}: Verifiable Criteria Evaluation in Certificate Issuance}%
{Abe \MakeLowercase{\textit{et al.}}: Verifiable Criteria Evaluation in Certificate Issuance}
\def\paperkeywords{Claim Validation, Digital Certificates, Certificate Issuance, Verifiable Credentials, Zero-Knowledge Proof}
 
\maketitle
\begin{abstract}
A digital certificate, such as a verifiable credential, represents that
a certifier, as the certificate issuer, has validated a claim indicated
in the certificate. However, a validator, as the certificate recipient,
can verify only the certifier's signature and must trust that the
certifier has validated the claim according to the certifier's policy.
Existing schemes, such as Certificate Transparency and audits, track
issuance or check it retrospectively, but do not confirm the validation
each issuance presupposes. To address this gap, we propose a scheme that
lets the validator verify, per certificate, the deterministic part of
the certifier's validation. We define ``validation criteria'' as a part
of the certifier's policy expressible as deterministic predicates, and
split the validation into criteria evaluation and the remaining
discretionary judgment. In the proposed scheme, the certifier embeds in
the certificate commitments to the criteria and the evidence, and a
zero-knowledge proof that the criteria evaluation has yielded true. The
validator can verify the evaluation without seeing the evidence, which
may contain the subject's private information. With the proposed scheme,
the validator's trust in the certifier is reduced to policy adoption,
criteria formalization, and discretionary judgment. We implemented a
prototype for mortgage pre-approval and evaluated its performance.
 \end{abstract}
\begin{IEEEkeywords}
\paperkeywords
\end{IEEEkeywords}
\section{Introduction}
Digital certificates are signed data that allow one entity to make an
assertion about a subject. They are widely used, for example, for
identity documents, in the form of X.509 certificates and verifiable
credentials (VC)~\cite{VCDM2,rfc5280}. However, the data
model standards for digital certificates leave out of scope whether the
claim in a certificate is valid. To address this gap, we modeled claim
validation as the act by which a validator decides whether a claim meets
the validator's policy~\cite{claimValidation}. We also
proposed a model for a validator that cannot validate a claim directly.
In that model, the validator validates the claim indirectly through a
certificate issued by a certifier that can validate the claim directly.
In this certificate-based model, the validator trusts that the certifier
has validated the claim, and regards the claim as valid by verifying the
signature on the certificate.
However, the validator cannot determine from the certificate alone
whether the certifier has actually validated the claim. Therefore, if a
certifier issues a certificate for an unvalidated claim, the validator
misjudges the claim as valid. Existing schemes such as audits and
Certificate Transparency (CT)~\cite{ct} check the
certifier's issuance retrospectively, but they are not a means to verify
the validation that the issuance of an individual certificate
presupposes. If the evidence the certifier has examined is presented to
the validator, the validator itself can examine the evidence according
to the certifier's policy. Yet this disclosure would reveal the
subject's private information contained in the evidence.
In this paper, we approach this issue by decomposing the proposition
that the validator trusts: ``the certifier has validated the claim.''
First, we define ``validation criteria'' as a computer-executable
description of a part of the policy expressible as deterministic
predicates. With the validation criteria, the proposition decomposes
into policy adoption, criteria formalization, criteria evaluation, and
discretionary judgment. Of these, the criteria evaluation is
deterministic, so we focus on it to make the evaluation verifiable. We
then organize the threats to the evaluation into three: substitution of
the criteria, substitution of the input, and forgery of the result.
To address these threats, we propose a scheme that lets the validator
verify, for each certificate and without seeing the evidence, that the
evaluation under the criteria has yielded true. In the proposed scheme,
the certifier writes the criteria as a program in a general-purpose
language such as Rust and proves its execution on a zero-knowledge
virtual machine (zkVM). The certifier then embeds two components in the
certificate: commitments to this program and to the evidence, and a
zero-knowledge proof that the evaluation of the claim and the committed
evidence under the criteria has yielded true. The proof system requires
no trusted setup, and the validator verifies the proof without relying
on a third party. Consequently, the certifier cannot produce a
certificate that passes the validator's verification unless the
evaluation of the claim and the committed evidence under the identified
criteria yields true. As a result, trust in the certifier is reduced to
three elements: policy adoption, criteria formalization, and
discretionary judgment. We implemented a prototype of the proposed
scheme on the Jolt zkVM and SD-JWT VC, with mortgage pre-approval as the
use case, and evaluated its performance.
Our conference paper~\cite{SDIM2026} presented the core
idea and a preliminary implementation. In this paper, we add a
decomposition of the proposition that the validator trusts, along with
definitions of the threats and requirements. We also replace the
construction based on a dedicated circuit, whose proof system requires a
trusted setup, with one based on a zkVM, whose proof system requires
none, and evaluate its performance. The contributions of this paper are
as follows.
\begin{itemize}
\tightlist
\item
  \textbf{Decomposition of trust and requirements}: We decompose the
  proposition that the validator trusts about the certifier into four
  elements. On this basis, we define three threats to the criteria
  evaluation and seven requirements.
\item
  \textbf{Design}: To move the criteria evaluation from trust to
  verification, we design a scheme that embeds commitments and a
  zkVM-based zero-knowledge proof in the certificate. We also give the
  rationale for the design and the scope of the validator's trust.
\item
  \textbf{Implementation and evaluation}: We implement a prototype on
  SD-JWT VC and the Jolt zkVM, and show through negative tests and
  measurements that the proposed scheme works and what its overhead is.
\end{itemize}
In summary, the contribution of this paper is a construction that makes
the criteria evaluation, within the validation that certificate issuance
presupposes, verifiable for each certificate while keeping the evidence
confidential.
The rest of this paper is organized as follows. In
Sec.~\ref{sec:background}, we present the claim validation model and use
case. In Sec.~\ref{sec:problem}, we describe the decomposition of trust,
the threats, and the requirements. In Sec.~\ref{sec:design}, we present
the design of the proposed scheme. In Sec.~\ref{sec:security}, we
discuss the assumptions, how the requirements are satisfied, and the
scope of the validator's trust with the proposed scheme. In
Sec.~\ref{sec:implementation}, we present the prototype, and in
Sec.~\ref{sec:evaluation} we evaluate its performance. In
Sec.~\ref{sec:discussion}, we discuss the limitations and future work
toward deployment. We describe related work in Sec.~\ref{sec:related}.
Finally, Sec.~\ref{sec:conclusion} concludes the paper.
\section{A Model of Claim Validation and a Use
Case}\label{sec:background}
In this section, we present the model of claim validation and the use
case this paper builds on. First, we restate the model and terms of
certificate-based claim validation. Next, we present the use case used
throughout this paper.
\subsection{Certificate-Based Claim
Validation}\label{sec:background:claimValidation}
Most certificate standards guarantee tamper detection through digital
signatures but leave the validity of the claim out of
scope~\cite{rfc5280,VCDM2,SDJWTVC}. In our earlier claim
validation model, we distinguished ``validation'' of a claim, a judgment
based on a policy that depends on the validator's intent, from
``verification'' of matters that do not depend on intent, such as
signatures~\cite{claimValidation}. Following this model,
we use the terms below. A claimant is an entity that makes an assertion,
and a claim is the statement that the claimant asserts. Evidence is
grounds that support the claim. A policy is the set of rules by which an
entity that validates a claim decides that the claim is valid, possibly
including natural-language descriptions. The validator is an entity that
validates the claim by examining the evidence the claimant presents,
according to the validator's own policy.
We call an entity that can validate the claim directly and that issues
certificates a ``certifier.'' When the validator lacks the necessary
knowledge or evidence, the validator uses a certificate issued by a
certifier. In terms of digital certificate standards such as the W3C
Verifiable Credentials Data Model (VCDM)~\cite{VCDM2},
the certifier corresponds to the issuer of the certificate, the claimant
to its holder, and the validator to the verifier. In this setting, the
validator can verify only the certifier's signature on the certificate,
and the certificate does not directly show the validity of the claim.
Building on this model, we take ``trust'' to mean regarding a
proposition about an entity's properties or behavior as true without
confirming it oneself. That is, the validator trusts that the certifier
has validated the claim according to the certifier's policy. By
verifying the signature, the validator confirms that the certifier has
issued the certificate, and regards the claim as valid because
validation is a precondition of issuance.
\subsection{Use Case: Mortgage
Pre-Approval}\label{sec:background:usecase}
\begin{figure}[t]
\centering
\pandocbounded{\includegraphics[width=\linewidth,keepaspectratio,alt={Claim validation with a pre-approval letter in a real-estate transaction. The lender is the certifier, the buyer the claimant, and the seller the validator. The supervisory authority audits the lender.}]{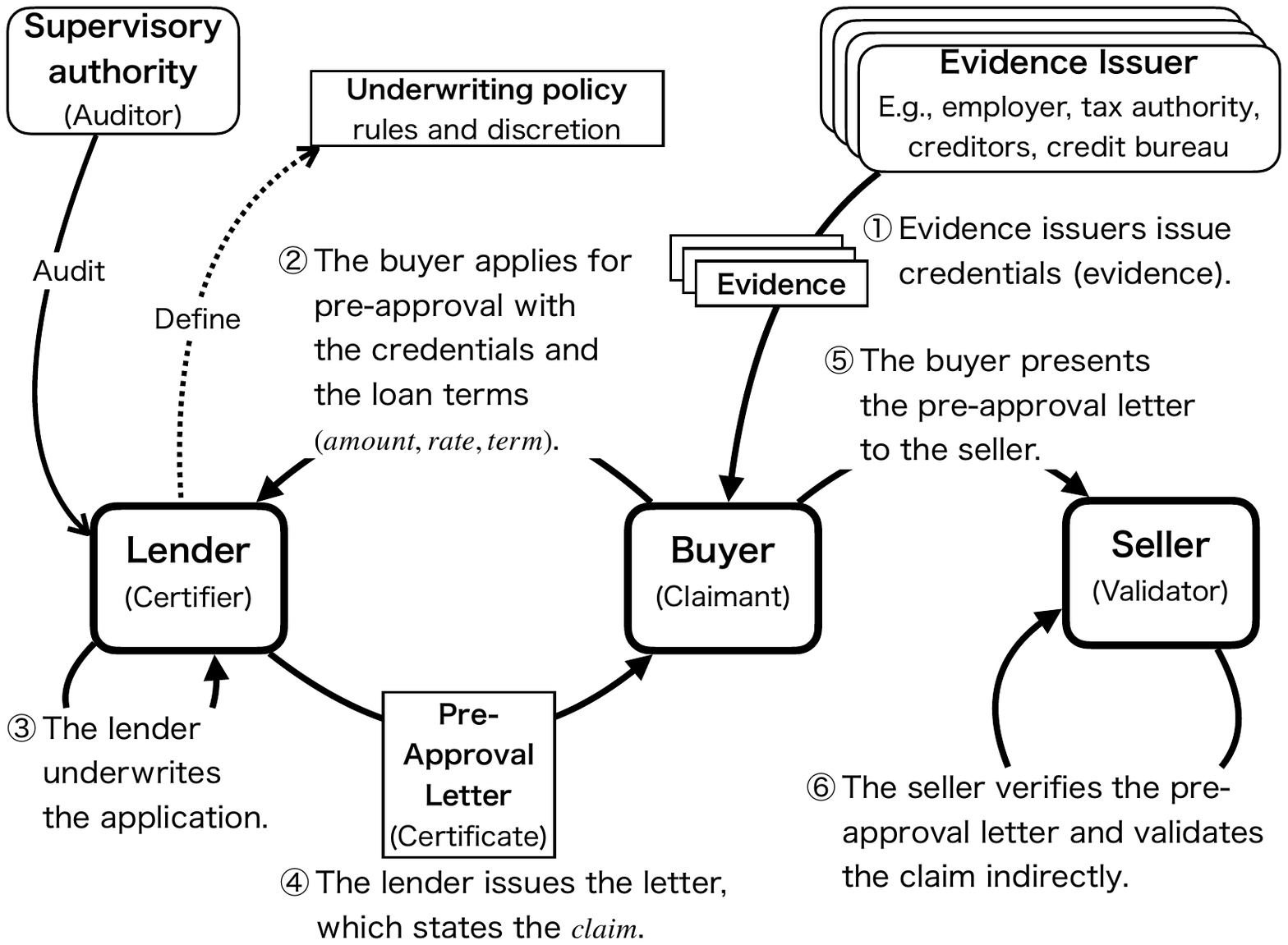}}
\caption{Claim validation with a pre-approval letter in a real-estate
transaction. The lender is the certifier, the buyer the claimant, and
the seller the validator. The supervisory authority audits the
lender.}\label{fig:UseCase}
\end{figure}

We take mortgage pre-approval as the use case of this paper.
Fig.~\ref{fig:UseCase} shows an overview of the use case. Before
offering to buy real estate, the buyer, as the claimant, asserts that
the buyer can repay a loan of a given amount, note rate, and term. That
is, the claim in this use case is ``the subject \(\mathit{sub}\) can
repay a loan with terms
\((\mathit{amount}, \mathit{rate}, \mathit{term})\) as of the reference
date \(\mathit{as\_of}\).'' The seller is the validator but cannot
directly judge the buyer's capacity to repay. The lender acts as the
certifier and underwrites the buyer's application based on evidence of
income, debts, employment, and credit history. The lender then issues a
pre-approval letter that states the buyer's capacity to repay. The
evidence for the application consists of credentials issued to the buyer
by employers, the tax authority, creditors, and credit bureaus. The
buyer presents them to the lender with the application. Hereafter, we
call an entity that issues evidence an ``evidence issuer.'' In this use
case, the certifier's policy is the lender's underwriting policy, which
follows the Ability-to-Repay rule and investors' guidelines, sets limits
such as a maximum debt-to-income (DTI) ratio, and leaves room for
discretion~\cite{ATRRule,FannieMaeGuide}. The seller
uses the letter to validate the buyer's claim. Typically, a supervisory
authority or similar body audits the lender, so the seller trusts that
the lender has underwritten the application according to its
underwriting policy.
\section{Issues in Certificate-Based Claim
Validation}\label{sec:problem}
In this section, we discuss the issues in certificate-based claim
validation. First, we decompose the proposition the validator trusts
about the certifier into four elements. Next, we define the threats and
review the limitations of existing schemes. On that basis, we define the
seven requirements for the proposed scheme.
\subsection{Validation Criteria and the Four
Elements}\label{sec:problem:elements}
A policy, such as the underwriting policy of the use case, is typically
written in natural language. Thus, it cannot always be fully described
as a deterministic procedure. We therefore define ``validation
criteria'' as a computer-executable description of a part of a policy
expressible as deterministic predicates. Hereafter, we call the
validation criteria simply criteria. In this paper, we treat the
criteria as a program that takes a claim and evidence as inputs. The
program outputs true or false as the result of evaluating the claim and
the evidence under the criteria. The certifier judges the rest of the
policy, not covered by the criteria, at the certifier's discretion.
Therefore, the proposition ``the certifier adopts the policy and has
validated the claim according to the policy'' decomposes into the
following four elements.
\begin{description}
\tightlist
\item[Policy adoption]
The certifier has set the policy as its issuance rule.
\item[Criteria formalization]
The criteria faithfully formalize a part of the policy expressible as
deterministic predicates.
\item[Criteria evaluation]
The evaluation of the claim and the evidence under the criteria has
yielded true.
\item[Discretionary judgment]
The certifier has judged affirmatively, based on the evidence and
possibly other material, the part of the policy that is not covered by
the criteria.
\end{description}
Hereafter, we say that ``the evaluation holds'' when the evaluation of
the claim and the evidence under the criteria has yielded true. In the
model of Sec.~\ref{sec:background:claimValidation}, the validator trusts
all four elements as a whole, based solely on signature verification. Of
these, neither the criteria formalization nor the discretionary judgment
can be decided deterministically, since a policy includes natural
language and leaves room for discretion. The policy adoption is what the
certifier states by issuing the certificate, so the validator can
confirm only that the certifier states it. The remaining element, the
criteria evaluation, is deterministic and can be confirmed by
computation. We therefore focus on the criteria evaluation and propose a
scheme by which the validator can verify that the evaluation holds. We
describe this decomposition in predicates in
Appendix~\ref{sec:appendix}.
\subsection{Threat Model}\label{sec:problem:threats}
In the model of Sec.~\ref{sec:background:claimValidation}, the validator
cannot detect that a certificate has been issued for an unvalidated
claim. We call a certifier that may issue such certificates a
``corrupted certifier.'' We assume that the validator cannot distinguish
a corrupted certifier's mistakes from malice. Therefore, the threats and
requirements below are independent of the certifier's intent.
To confirm that the evaluation holds, the validator must identify the
criteria and all inputs used in the evaluation, and confirm that the
result was true. However, a certificate identifies only the claim and,
at most, the policy~\cite{rfc5280}. Therefore, the
threats to the evaluation posed by a corrupted certifier fall into three
kinds.
\begin{description}
\tightlist
\item[Threat-1 (Criteria Substitution)]
The criteria of the evaluation that the issuance presupposes are not the
criteria identified as corresponding to the certificate.
\item[Threat-2 (Input Substitution)]
The inputs to the evaluation that the issuance presupposes are not the
claim in the certificate and the evidence identified as corresponding to
the certificate.
\item[Threat-3 (Result Forgery)]
The evaluation that the issuance presupposes does not hold; that is, the
result of the evaluation was not true.
\end{description}
In the use case, Threat-1 is the case where the lender underwrites with
a DTI limit other than that of the criteria identified as corresponding
to the letter. Threat-2 is the case where the lender carries over the
result of another application. Threat-3 is the case where the lender
issues the letter despite a negative result or without underwriting.
Once these threats are addressed, the validator can identify the
criteria and then judge whether to accept the criteria. Since this
acceptance of the criteria is the validator's judgment, whether the
criteria themselves are appropriate is outside the scope of this paper.
Likewise, the authenticity of the evidence the certifier uses in
validation, the selection of the evidence used in the evaluation, and
the validation of the claims in the evidence are out of scope. However,
checks such as verifying the evidence issuer's signature can be included
in the criteria, because such verification is deterministic and
independent of intent.
\subsection{Limitations of Existing Schemes}\label{sec:problem:existing}
Existing schemes that check certificate issuance reinforce trust in the
certifier as a whole, but do not confirm that the evaluation holds for
an individual certificate. A third-party audit of the certifier is a
sampled, retrospective check whose link to individual certificates
relies on the certifier's issuance records~\cite{cabf}.
Certificate Transparency is a scheme in which a certifier logs issuance
events and third-party monitors retrospectively detect irregular
issuance~\cite{ct}. However, a corrupted certifier may
log the issuance of a certificate for an unvalidated claim as regular
issuance. In addition, under either scheme, the entity that checks is a
third party, not the validator. As a naive approach, the certificate
could include the evidence so that the validator itself runs the
published criteria. For example, the W3C VCDM defines an evidence
property that lets an issuer include supporting information in a
credential~\cite{VCDM2}. This approach lets the
validator confirm that the evaluation holds, but it discloses private
information in the evidence, such as the employer and debts, to the
validator.
\subsection{Requirements}\label{sec:problem:requirements}
From the three threats described in Sec.~\ref{sec:problem:threats} and
the limitations reviewed in Sec.~\ref{sec:problem:existing}, we derive
the following requirements.
\begin{description}
\tightlist
\item[R-1 (Criteria Identification)]
The validator can uniquely identify the criteria of the evaluation that
the issuance presupposes.
\item[R-2 (Input Consistency)]
The validator can confirm that the inputs to the evaluation that the
issuance presupposes are the claim in the certificate and the evidence
uniquely identified by the certificate.
\item[R-3 (Evaluation Soundness)]
The validator can confirm that the evaluation that the issuance
presupposes holds; that is, the result of the evaluation was true.
\item[R-4 (Per-Certificate Verifiability)]
The validator can confirm that the evaluation holds for each
certificate.
\item[R-5 (Verification-Time Availability)]
The validator can confirm that the evaluation holds at the time the
validator verifies the certificate.
\item[R-6 (Self-Verifiability)]
The validator can confirm that the evaluation holds by its own checks,
starting from the certificate, without relying on a third party.
\item[R-7 (Evidence Confidentiality)]
The validator can confirm that the evaluation holds without seeing the
evidence.
\end{description}
R-1 to R-3 address Threat-1 to Threat-3. R-4 to R-6 address the sampled
nature of audits, the retrospective detection of Certificate
Transparency, and the reliance of both on third parties to perform the
check. R-7 addresses the limitation of the naive approach. Not seeing
the evidence means that, through this confirmation, the validator learns
about the evidence only that the evaluation holds and what it implies.
R-2 requires the evidence to be uniquely identified and does not require
disclosure.
\section{Design}\label{sec:design}
In this section, we propose a scheme that satisfies the requirements by
embedding in the certificate a proof that the evaluation holds. We
describe the building blocks, design decisions, data model, relation and
program construction, and issuance and verification in turn.
\subsection{Building Blocks}\label{sec:design:preliminaries}
A zero-knowledge proof is a cryptographic proof that lets a prover
convince a verifier that a statement holds while revealing nothing
beyond that fact. The statement is a relation \(\mathcal{R}(x, w)\)
between a public input \(x\) and a private input \(w\). We use two
properties of zero-knowledge proofs. Knowledge soundness means that if a
proof passes verification, a private input \(w\) such that
\(\mathcal{R}(x, w)\) holds exists, and it can be obtained from the
prover. Zero knowledge means that the proof reveals nothing beyond the
public input and that the relation holds.
Some zero-knowledge proof systems express the relation as an arithmetic
circuit, and others, called zkVMs, prove the execution of a program in a
general-purpose language~\cite{pinocchio,zkvm}. In a
zkVM, the executed program is identified by a verification key
\(\mathit{vk}\) derived from the program. Therefore, a zkVM proof
\(\pi\) that passes verification under \(\mathit{vk}\) shows that the
program identified by \(\mathit{vk}\) was executed on the public input.
Some proof systems require a trusted setup to generate their public
parameters, and an entity knowing its trapdoor can break soundness. In
contrast, a proof system that requires no trusted setup is called
``transparent,'' and anyone can generate its public parameters from
public information.
A commitment is a short value that fixes another value. It has two
properties: binding, by which the value cannot be changed afterward, and
hiding, by which the value cannot be learned. The committing entity
opens the commitment by showing the value, and others can verify the
opening.
\subsection{Design Decisions}\label{sec:design:decisions}
In this subsection, we describe three design decisions that satisfy the
requirements of Sec.~\ref{sec:problem:requirements}, based on the
limitations of the existing schemes in Sec.~\ref{sec:problem:existing}
and on our conference paper.
As the first design decision, we use a cryptographic proof that the
evaluation holds. The existing schemes do not confirm that the
evaluation holds for an individual certificate, and the naive approach
of including the evidence in the certificate discloses the evidence. To
overcome both limitations, the proposed scheme applies a zero-knowledge
proof to the criteria, as in our conference paper, with the evidence in
the private input, and includes in the certificate commitments to the
criteria and to the evidence. The validator can thereby verify by
itself, for the identified criteria, that the evaluation holds without
seeing the evidence.
As the second design decision, we write the criteria as a program for a
zkVM. In our conference paper, we expressed the criteria as an
arithmetic circuit. With a circuit, the proof could not easily cover the
verification of the signatures on the evidence and the extraction of
values from the evidence. With a zkVM, the criteria are a program in a
general-purpose language, and the proof covers these steps. The proof
can thus show that the claim in the certificate has been evaluated
against the values extracted from the committed evidence. In addition,
the verification key derived from the program identifies the criteria.
As the third design decision, we use a transparent proof system, which
requires no trust in a setup. In our conference paper, we used PLONK, a
proof system with a trusted setup~\cite{plonk}.
Identifying the criteria and confirming the evaluation therefore
depended on trust in the setup participants. A transparent proof system
lets the validator generate the public parameters itself and removes
this trust.
\subsection{Data Model}\label{sec:design:dataModel}
\begin{figure}[t]
\centering
\pandocbounded{\includegraphics[width=\linewidth,keepaspectratio,alt={Data model of the proposed scheme. The certifier embeds the validation proof in the certificate: \textbackslash mathit\{cm\}\_c, \textbackslash mathit\{cm\}\_e, and the proof \textbackslash pi that the evaluation of the claim and the evidence \textbackslash mathit\{evid\} under the criteria \textbackslash mathit\{crit\} has yielded true.}]{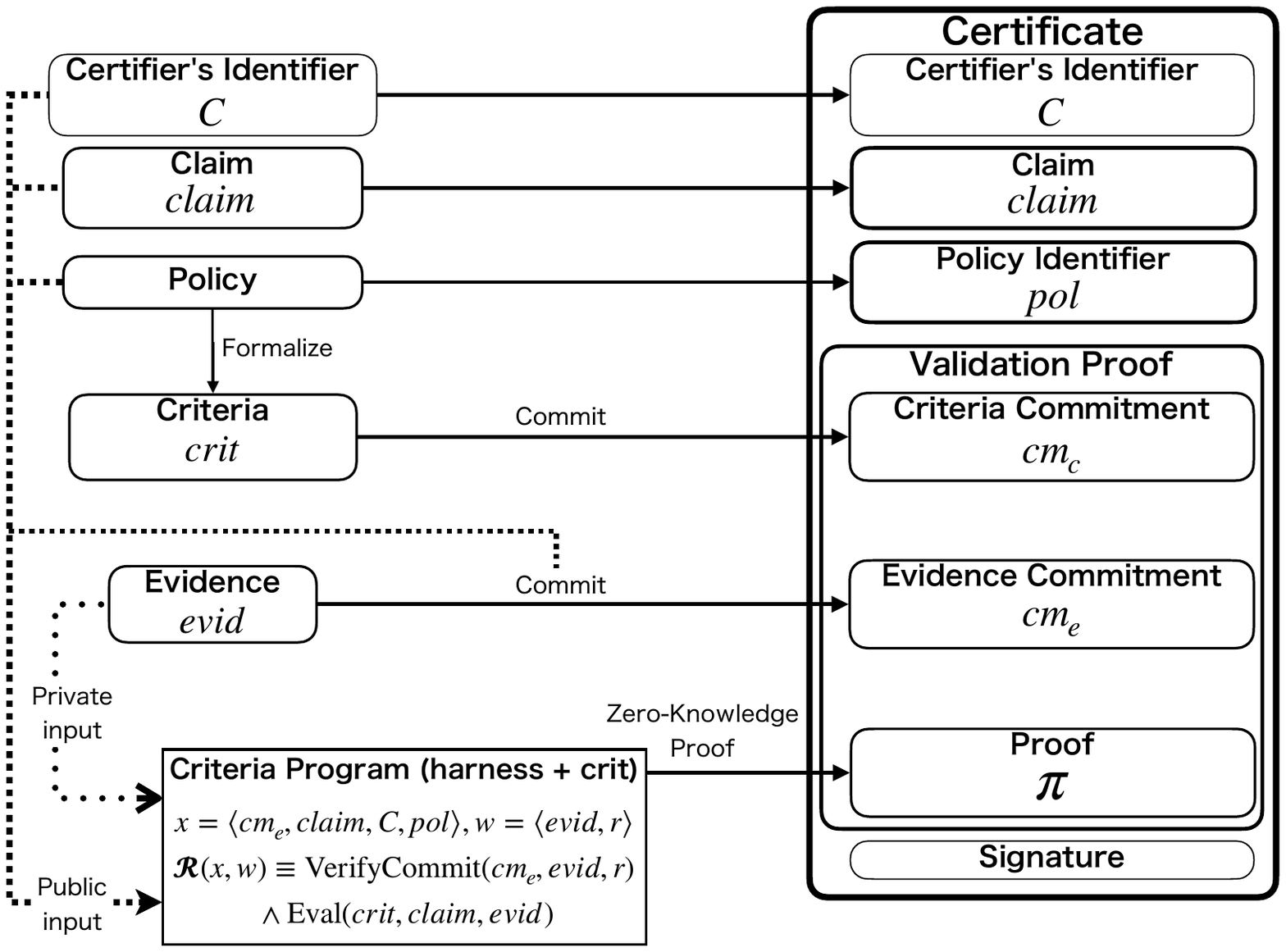}}
\caption{Data model of the proposed scheme. The certifier embeds the
validation proof in the certificate: \(\mathit{cm}_c\),
\(\mathit{cm}_e\), and the proof \(\pi\) that the evaluation of the
claim and the evidence \(\mathit{evid}\) under the criteria
\(\mathit{crit}\) has yielded true.}\label{fig:datamodel}
\end{figure}

Fig.~\ref{fig:datamodel} shows the data model of the proposed scheme.
Hereafter, \(C\) denotes the identifier of the certifier,
\(\mathit{pol}\) the identifier of the policy, \(\mathit{crit}\) the
criteria, and \(\mathit{evid}\) the evidence. Let \(\mathit{cm}_c\) be
the commitment to the criteria and \(\mathit{cm}_e\) the commitment to
the evidence. We call the tuple of \(\mathit{cm}_c\), \(\mathit{cm}_e\),
and a zero-knowledge proof \(\pi\) the ``validation proof.'' A
certificate in the proposed scheme consists of the certifier's
identifier, the claim, the policy identifier, the validation proof, and
the certifier's signature. The commitment \(\mathit{cm}_c\) identifies
the criteria, and \(\mathit{cm}_e\) uniquely identifies the evaluated
evidence without disclosing it. The proposed scheme therefore relies
only on the binding property of \(\mathit{cm}_c\) for the public
criteria, and on both the binding and hiding properties of
\(\mathit{cm}_e\) for the confidential evidence. The proof \(\pi\) shows
that the evaluation holds for these criteria and this evidence.
\subsection{Relation and Program
Construction}\label{sec:design:relation}
In this subsection, we define the relation \(\mathcal{R}\) that \(\pi\)
proves in the proposed scheme and describe the construction of the zkVM
program that decides it. The public input \(x\) consists of
\(\mathit{cm}_e\), the claim, the identifier \(C\) of the certifier, and
the identifier \(\mathit{pol}\) of the policy. The private input \(w\)
consists of the evidence and the random value \(r\) used to open
\(\mathit{cm}_e\). The identifiers \(C\) and \(\mathit{pol}\) are
included in the public input to tie the proof to its certifier and
policy. We write
\(\mathrm{VerifyCommit}(\mathit{cm}_e, \mathit{evid}, r)\) for the
statement that the verification of opening \(\mathit{cm}_e\) with
\(\mathit{evid}\) and \(r\) passes. Likewise, we write
\(\mathrm{Eval}(\mathit{crit}, \mathit{claim}, \mathit{evid})\) for the
statement that the evaluation of \(\mathit{claim}\) and
\(\mathit{evid}\) under \(\mathit{crit}\) yields true. With these, for
the criteria \(\mathit{crit}\) that \(\mathit{cm}_c\) identifies, we
define \(\mathcal{R}\) as follows. \[
\begin{aligned}
& x = \langle \mathit{cm}_e, \mathit{claim}, C, \mathit{pol} \rangle, \quad w = \langle \mathit{evid}, r \rangle \\
& \mathcal{R}(x, w) \equiv \mathrm{VerifyCommit}(\mathit{cm}_e, \mathit{evid}, r) \\
& \qquad \land \mathrm{Eval}(\mathit{crit}, \mathit{claim}, \mathit{evid})
\end{aligned}
\]
The zkVM program that decides \(\mathcal{R}\) consists of a common
``harness'' defined by the proposed scheme and the criteria written by
the certifier. The criteria are implemented only as a function that
takes the claim and the evidence and returns true or false. The harness
takes \(x\) and \(w\) as inputs, verifies the opening of
\(\mathit{cm}_e\) with the evidence and \(r\), and then calls the
function that implements the criteria. The program terminates normally
only when this verification passes and the function returns true.
Therefore, a program that follows this construction decides
\(\mathcal{R}\), and the verification key \(\mathit{vk}(\mathit{crit})\)
derived from the program identifies the criteria \(\mathit{crit}\).
Hereafter, we call the program built from the criteria \(\mathit{crit}\)
together with the harness the ``criteria program.'' Accordingly, the
value \(\mathit{crit}\) committed in \(\mathit{cm}_c\) and used in
\(\mathit{vk}(\mathit{crit})\) refers to the criteria program. The
commitment \(\mathit{cm}_c\) is not part of the public input. Instead,
it fixes the criteria program in the signed certificate, and the
validator verifies \(\pi\) under the verification key derived from the
program identified by \(\mathit{cm}_c\). Within the procedure of
Sec.~\ref{sec:design:procedure}, the validator confirms that the program
the certifier publishes follows this construction.
\subsection{Issuance and Verification}\label{sec:design:procedure}
To issue certificates with validation proofs, the certifier implements
in advance the criteria derived from its policy as a criteria program.
The certifier then computes \(\mathit{cm}_c\), publishes the source and
build settings of the program under the certifier's identifier, and
keeps them available.
For each issuance, the certifier examines the evidence: it generates
\(\pi\) with the criteria and makes the discretionary judgment on the
part of the policy not covered by them. In generating \(\pi\), the
public input and the private input are \(x\) and \(w\) of
Sec.~\ref{sec:design:relation}. The certifier uses a fresh random value
\(r\) for \(\mathit{cm}_e\) at each issuance. Finally, the certifier
signs a certificate containing the certifier's identifier, the claim,
the policy identifier, and the validation proof.
The validator's procedure consists of two stages: the ``prior
judgments,'' made once per certifier, policy, and criteria program, and
the ``per-certificate verification,'' four checks performed on each
received certificate.
As the prior judgments, the validator makes the following two judgments
before verifying a certificate. First, the validator decides to use the
certificates that a specific certifier issues under a specific policy,
and makes this its own policy. As the basis for this decision, the
validator trusts the certifier's policy adoption and discretionary
judgment. Second, the validator reads the published source of the
criteria program and judges whether the criteria are acceptable as a
formalization of the policy. Since the criteria are implemented only as
a decision function and the opening verification and the termination
condition lie in the harness, the validator reads and judges only what
the criteria decide. No item in the prior judgments trusts that the
evaluation itself holds.
The per-certificate verification consists of the following four checks,
which we call Checks 1 to 4.
\begin{description}
\tightlist
\item[Check 1 (signature verification)]
Obtain the signature verification key from the certifier identifier in
the certificate and verify the signature on the certificate.
\item[Check 2 (criteria identification)]
Obtain the source and build settings of the criteria program from the
certifier identifier in the certificate. We denote its criteria by
\(\mathit{crit}_0\). Check that the program follows the construction of
Sec.~\ref{sec:design:relation}, build it, and confirm that
\(\mathit{cm}_c\) can be opened with \(\mathit{crit}_0\).
\item[Check 3 (proof verification)]
Assemble the public input \(x\) from the certificate, generate the
public parameters from public information, and verify \(\pi\) under the
verification key \(\mathit{vk}(\mathit{crit}_0)\) of the
\(\mathit{crit}_0\) identified in Check 2.
\item[Check 4 (matching against the prior judgments)]
Confirm that the certifier and the policy in the certificate are those
set in the prior judgments, and that the validator has accepted the
\(\mathit{crit}_0\) identified in Check 2 as a formalization of that
policy.
\end{description}
Checks 1 to 4 can all be performed by computation. Checks 1 to 3 do not
use the prior judgments, and Check 4 merely matches the certificate
against them. In Check 2, the validator can obtain the criteria program,
confirm the construction, and build it once per criteria program,
keeping the result so that only the opening of \(\mathit{cm}_c\) is
verified per certificate.
\section{Security Discussion}\label{sec:security}
In this section, we state the assumptions of the proposed scheme and
discuss how it satisfies the requirements. We also discuss the scope of
the validator's trust. We consider a corrupted certifier, which can sign
arbitrary certificates, publish arbitrary programs, generate proofs for
arbitrary programs and inputs, and reuse evidence. The discussion in
this section concerns the properties of the proposed scheme and is not a
computational security proof.
Appendix~\ref{sec:appendix} gives this discussion as a
derivation in predicates.
\subsection{Assumptions and Premises}\label{sec:security:assumptions}
In this subsection, we state what the proposed scheme rests on:
``cryptographic assumptions,'' which are properties of the cryptographic
mechanisms, and ``deployment premises,'' which are conditions for these
mechanisms to work as intended in a deployment. The cryptographic
assumptions are as follows.
\begin{itemize}
\tightlist
\item
  \textbf{Signature}: if the signature on a certificate passes
  verification, the certifier has issued that certificate.
\item
  \textbf{Commitment binding}: no entity can present two different
  openings of one commitment.
\item
  \textbf{Knowledge soundness of the proof}: if \(\pi\) passes
  verification under a verification key, the prover holds a private
  input that satisfies, together with the public input, the relation
  decided by the program that the verification key identifies.
\item
  \textbf{Hiding and zero knowledge}: the commitment to the evidence is
  hiding, and the proof system adopted has the zero-knowledge property.
\end{itemize}
The first three assumptions support the per-certificate verification,
and the last supports the confidentiality of the evidence.
The deployment premises are as follows.
\begin{itemize}
\tightlist
\item
  \textbf{Key correspondence}: the key used for signature verification
  is associated with the certifier through existing key management, and
  the implementation of signature verification behaves as specified.
\item
  \textbf{Transparent proof system}: the validator generates the public
  parameters from public information, without a trusted setup.
\item
  \textbf{Implementation correctness}: the implementations of the
  harness, the proof verifier, the zkVM, and the toolchain behave as
  specified, and a program that passes Check 2 decides \(\mathcal{R}\).
\item
  \textbf{Criteria availability}: what the certifier published as the
  criteria program can be obtained from the certifier's identifier.
\item
  \textbf{Reproducible build}: the published source and build settings
  yield the same program as the one for which the certifier computed
  \(\mathit{cm}_c\).
\end{itemize}
We call the first three deployment premises the ``soundness premises''
and the last two the ``completeness premises.'' If a soundness premise
fails, the validator may derive a wrong conclusion. In addition, if a
completeness premise fails, the validator cannot complete Check 2. All
guarantees stated below also rest on the cryptographic assumptions.
\subsection{How the Requirements Are
Satisfied}\label{sec:security:requirements}
In this subsection, we describe what follows when Checks 1 to 3 pass,
based on the cryptographic assumptions and the soundness premises.
First, the certifier has issued the certificate, and \(\mathit{cm}_c\)
opens only to the \(\mathit{crit}_0\) that the validator obtained and
built in Check 2. Next, the prover of \(\pi\) holds evidence that opens
\(\mathit{cm}_e\), this evidence is uniquely identified by
\(\mathit{cm}_e\), and the evaluation of the claim in the certificate
and this evidence under \(\mathit{crit}_0\) has yielded true. Therefore,
under the soundness premises and without trusting the certifier, the
validator can confirm that the evaluation holds for the identified
criteria and the committed evidence. This conclusion does not depend on
whether the validator accepts \(\mathit{crit}_0\) as a formalization of
the policy. Table~\ref{table:mechanisms} shows which
mechanism satisfies each requirement and what it rests on.
\begin{table*}[t]
  \caption{How Each Requirement Is Satisfied: the mechanism of the proposed scheme and what it rests on; all rows also rest on the soundness premises}
  \label{table:mechanisms}
  \centering
  \footnotesize
  \setlength{\tabcolsep}{4pt}
  \begin{tabular}{@{}>{\raggedright\arraybackslash}p{0.05\textwidth}>{\raggedright\arraybackslash}p{0.12\textwidth}>{\raggedright\arraybackslash}p{0.47\textwidth}>{\raggedright\arraybackslash}p{0.28\textwidth}@{}}
  \hline
  Req. & Addresses & Mechanism & Rests on \\
  \hline
  R-1 & Threat-1 & The signed certificate carries $\mathit{cm}_c$; Check 2 builds the published criteria program and opens $\mathit{cm}_c$ with it; Check 3 verifies $\pi$ under the key derived from the same program & Signature; binding; knowledge soundness \\
  R-2 & Threat-2 & The claim and $\mathit{cm}_e$ are in the public input that the validator assembles from the certificate; the harness verifies the opening of $\mathit{cm}_e$ before calling the function that implements the criteria & Knowledge soundness; binding \\
  R-3 & Threat-3 & The program terminates normally only when the function implementing the criteria returns true, and only a proof of normal termination passes Check 3 & Knowledge soundness \\
  R-4 & Sampled audits & Each certificate carries its own $\pi$, verified on the public input of that certificate & As R-1 to R-3 \\
  R-5 & Retrospective detection & $\pi$ is in the certificate and is verified when the certificate is verified & As R-1 to R-3 \\
  R-6 & Reliance on third parties & The validator derives the verification key from the criteria program it obtained and generates the public parameters itself & Transparent proof system \\
  R-7 & Disclosure of the evidence & The evidence is in the private input; in the certificate, only $\mathit{cm}_e$ and $\pi$ derive from it & Hiding; zero knowledge; issuance according to Sec.~\ref{sec:design:procedure} \\
  \hline
  \end{tabular}
\end{table*}
By the conclusion above, the proposed scheme satisfies R-1 to R-3. R-1
holds because \(\mathit{cm}_c\) opens only to \(\mathit{crit}_0\). R-2
holds because the evidence is uniquely identified by \(\mathit{cm}_e\).
R-3 holds because the evaluation under \(\mathit{crit}_0\) has yielded
true. These three requirements depend on implementation correctness
among the soundness premises, namely that a program that passes Check 2
decides \(\mathcal{R}\). For R-4 and R-5, \(\pi\) is generated per
certificate and carried in it, so the validator obtains the conclusion
above for each certificate when the validator verifies that certificate.
For R-6, the validator performs Checks 1 to 3 itself, using only the
certificate and the public information that can be obtained from the
certifier's identifier. For R-7, the evidence is in the private input
and appears in neither the certificate nor the public input. Through its
checks, the validator learns about the evidence only that the evaluation
holds and, as an implication, that the evidence satisfies the conditions
decided by \(\mathit{crit}_0\). This is because, by zero knowledge,
\(\pi\) reveals nothing beyond its public input and that the relation
holds. In addition, by hiding, the \(\mathit{cm}_e\) in the public input
reveals nothing about the evidence. We conclude that, under the
soundness premises, the proposed scheme satisfies all requirements, and
R-7 holds for certificates issued according to the procedure of
Sec.~\ref{sec:design:procedure}.
\subsection{Scope of Trust}\label{sec:security:trust}
\begin{figure}[t]
\centering
\pandocbounded{\includegraphics[width=\linewidth,keepaspectratio,alt={Treatment of the four elements: (a) with signature verification alone, the validator trusts the four elements as a whole. (b) With the proposed scheme, the criteria evaluation moves to per-certificate verification, and the validator trusts the other three individually. Dashed boxes: trust.}]{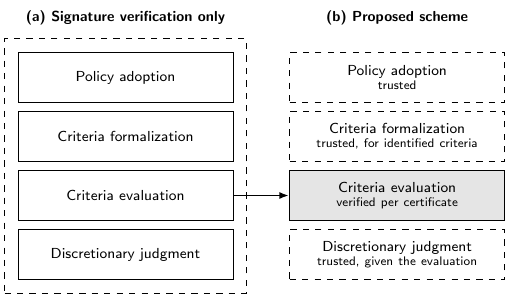}}
\caption{Treatment of the four elements: (a) with signature verification
alone, the validator trusts the four elements as a whole. (b) With the
proposed scheme, the criteria evaluation moves to per-certificate
verification, and the validator trusts the other three individually.
Dashed boxes: trust.}\label{fig:elements}
\end{figure}

The guarantee of Sec.~\ref{sec:security:requirements} covers only the
criteria evaluation. Of the four elements of
Sec.~\ref{sec:problem:elements}, the validator trusts only three under
the proposed scheme: policy adoption, criteria formalization, and
discretionary judgment. Fig.~\ref{fig:elements} shows how the four
elements are treated with signature verification alone and with the
proposed scheme.
With the proposed scheme, the validator no longer trusts the criteria
evaluation but confirms it by computation. This confirmation rests on
the cryptographic assumptions and on the correctness of the
implementation, including the harness. The validator still trusts the
policy adoption, which it cannot confirm. The validator trusts the
criteria formalization only for the identified criteria, which it reads
and accepts by its own judgment, as Sec.~\ref{sec:design:procedure}
describes. The validator trusts the discretionary judgment only on the
condition that the evaluation holds. In addition, \(\mathit{cm}_e\) ties
this judgment to the evidence input to the evaluation. On the other
hand, the proposed scheme depends on the other four deployment premises
in addition to the key correspondence, on which signature verification
alone also depends. The soundness premises are propositions about key
management and the implementations, not about the certifier's properties
or behavior, and the validator itself detects in Check 2 when a
completeness premise fails. Therefore, none of the premises constitutes
trust in the certifier. With signature verification alone, a corrupted
certifier can mislead the validator across all four elements. With the
proposed scheme, a corrupted certifier can mislead the validator across
the three elements that the validator trusts. The proposed scheme thus
does not change the scope of the certifier's validation but removes the
criteria evaluation from the propositions the validator trusts. A
corrupted certifier cannot produce a certificate that passes Checks 1 to
3 unless the evaluation holds for the identified criteria and the
committed evidence. However, what the criteria check about the evidence
is determined by the design of the criteria. Where the criteria do not
check the authenticity or the selection of the evidence, the guarantee
of Sec.~\ref{sec:security:requirements} does not cover these matters. If
the policy provides for them, they belong to the discretionary judgment.
We discuss the selection of the evidence in
Sec.~\ref{sec:discussion:limitations}.
\section{Implementation}\label{sec:implementation}
In this section, we describe the prototype implementation of the
proposed scheme. We implemented the prototype for the use case described
in Sec.~\ref{sec:background:usecase}. We first describe the overall
structure and the claim, evidence, and criteria of the use case. We then
describe how the prototype implements the design, and the negative
tests.
\subsection{Overview}\label{sec:implementation:overview}
\begin{figure*}[t]
\centering
\pandocbounded{\includegraphics[width=\linewidth,keepaspectratio,alt={Structure of the prototype. The certifier writes the criteria as a program, computes \textbackslash mathit\{cm\}\_c, and publishes the source, build settings, and proof-system settings (1), runs the program on the evidence and the claim (2), proves the run (3), and issues the SD-JWT VC (4). The validator receives the certificate and the published source, build settings, and proof-system settings and performs Checks 1 to 4 without the evidence.}]{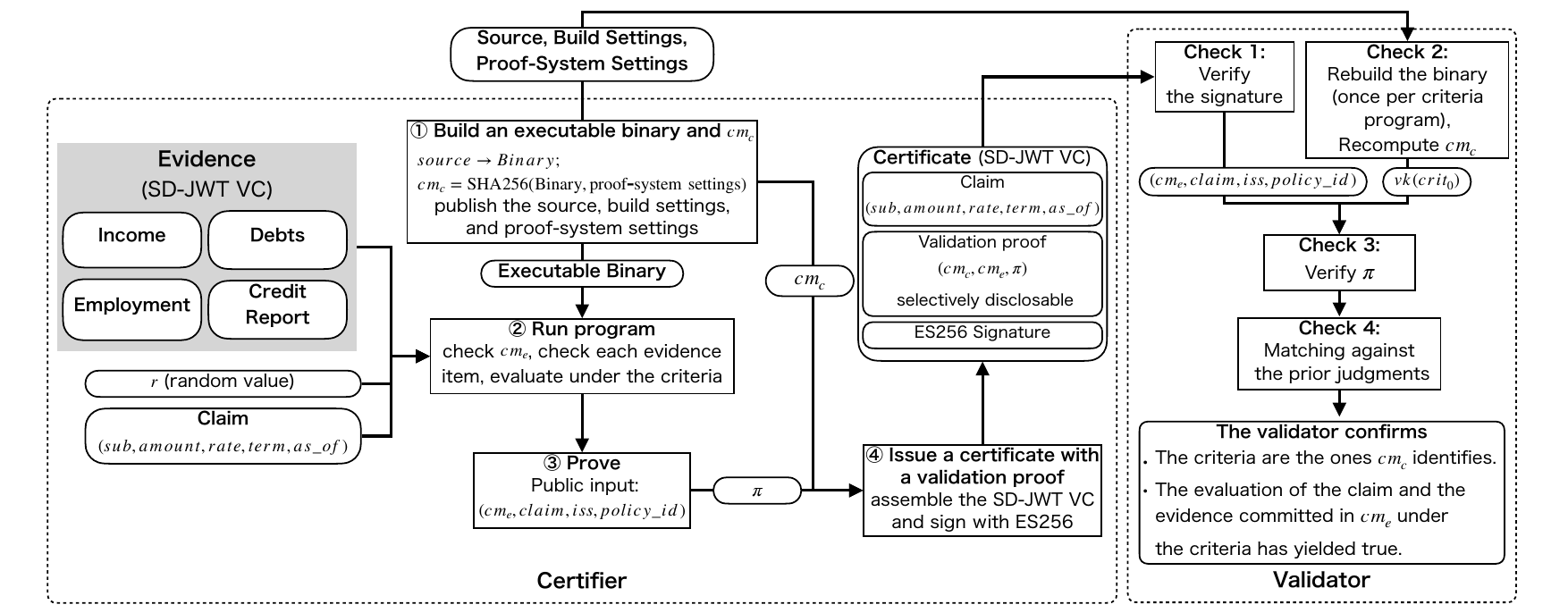}}
\caption{Structure of the prototype. The certifier writes the criteria
as a program, computes \(\mathit{cm}_c\), and publishes the source,
build settings, and proof-system settings (1), runs the program on the
evidence and the claim (2), proves the run (3), and issues the SD-JWT VC
(4). The validator receives the certificate and the published source,
build settings, and proof-system settings and performs Checks 1 to 4
without the evidence.}\label{fig:wide:architecture}
\end{figure*}

The prototype implements the certificate issuance and the verification
described in Sec.~\ref{sec:design:procedure}, together with four
criteria programs, one for each of the criteria D1 to D4 described in
Sec.~\ref{sec:implementation:criteria}. All of them are implemented in
Rust. Fig.~\ref{fig:wide:architecture} shows the overall structure of
the prototype. The certifier publishes the criteria program, runs it on
the evidence and the claim, and issues a certificate that contains a
proof of the run. The validator receives the certificate and the
published criteria program and performs Checks 1 to 4 without the
evidence. As the zkVM proof system for the prototype, we use Jolt, which
can prove the execution of a RISC-V program~\cite{jolt}.
In Jolt, we enable zero knowledge and use the Dory polynomial
commitment~\cite{dory}. We implemented the criteria as a
RISC-V program that runs on Jolt. The certificate is an SD-JWT VC that
the certifier signs with ECDSA on P-256 with SHA-256
(ES256)~\cite{SDJWT,SDJWTVC}.
\subsection{Claim, Evidence, and
Criteria}\label{sec:implementation:criteria}
In the prototype, the claim in the certificate is the tuple
\((\mathit{sub}, \mathit{amount}, \mathit{rate}, \mathit{term}, \mathit{as\_of})\).
The evidence consists of four types of SD-JWT VCs: income, debt,
employment, and credit-report credentials. The evidence and its evidence
issuers are fictitious, prepared for this use case. For each evidence
item, the criteria verify the ES256 signature and that the signer is an
evidence issuer the criteria allow. The criteria also check that the
subject identifier matches the \(\mathit{sub}\) of the claim and that
the item was issued within 4 months of \(\mathit{as\_of}\). In the
prototype, all evidence issuers use the same identifier for the same
subject.
Table~\ref{table:criteria} lists the criteria D1 to D4
implemented in the prototype. D1 to D4 simplify the underwriting
guidelines under the Ability-to-Repay rule, and each of D2 to D4 adds
one type of evidence and one decision to the previous one. In the
prototype, the set of evidence issuers the criteria allow is defined as
a constant in the criteria implementation. We call this set the
``evidence-issuer allowlist.'' The allowlist holds three evidence
issuers per evidence type. Neither the certificate nor the public input
carries which evidence issuer signed each item, because that would
identify the employer or creditors, contrary to R-7.
\begin{table}[t]
  \caption{Criteria D1 to D4 Implemented in the Prototype: $\mathit{pay}$ is the monthly payment for $(\mathit{amount}, \mathit{rate}, \mathit{term})$, $\mathit{income}$ is the sum of monthly incomes, $\mathit{debt}_j$ is the monthly payment of the $j$-th debt, and the thresholds follow the Selling Guide~\cite{FannieMaeGuide}}
  \label{table:criteria}
  \centering
  \footnotesize
  \setlength{\tabcolsep}{4pt}
  \begin{tabular}{llp{0.53\columnwidth}}
  \hline
  Criteria & Added evidence & Added decision \\
  \hline
  D1 & income & $\mathit{pay} \le 0.36\, \mathit{income}$ \\
  D2 & debts & $\mathit{pay} + \sum \mathit{debt}_j \le 0.36\, \mathit{income}$, excluding debts with $\le 10$ remaining payments \\
  D3 & employment & employment history of 24 months, no gap over 1 month in the last 12 months, employed at $\mathit{as\_of}$ \\
  D4 & credit report & no bankruptcy discharged within the last 4 years \\
  \hline
  \end{tabular}
\end{table}
\subsection{The Design in the
Prototype}\label{sec:implementation:correspondence}
In this subsection, we describe how the prototype implements the
components of Sec.~\ref{sec:design}, in the order of issuance,
verification, and the assumptions on Jolt.
\subsubsection{Issuance}\label{sec:implementation:issuance}
We implemented the criteria \(\mathit{crit}\) as a decision function
under the harness of Sec.~\ref{sec:design:relation}. In the prototype,
\(\mathit{cm}_c\) identifies the pair of the proof-system settings and
the executable binary, an Executable and Linkable Format (ELF) file,
built from the source of the criteria program. The proof-system settings
are the proof-system values fixed for this program: the memory layout,
the upper bound on the trace length, and the label of the seed of the
public parameters. The trace length is the number of steps the zkVM
executes for the program. The commitment \(\mathit{cm}_c\) is the
SHA-256 hash over the executable binary and the proof-system settings.
The certifier publishes the proof-system settings in addition to the
source and the build settings described in
Sec.~\ref{sec:design:procedure}.
For the generation of \(\pi\), the public input to the program is
\(\mathit{cm}_e\), the claim, and the certifier and policy identifiers
\texttt{iss} and \texttt{policy\_id} in the certificate. The private
input to the program is \(w = \langle \mathit{evid}, r \rangle\), where
\(r\) is the random value that makes \(\mathit{cm}_e\) hiding. The
private input \(\mathit{evid}\) consists of the credentials provided as
evidence, each paired with the public key of the evidence issuer. The
commitment \(\mathit{cm}_e\) is the SHA-256 hash over \(\mathit{evid}\)
and the 32-byte random value \(r\). Both \(\mathit{cm}_c\) and
\(\mathit{cm}_e\) are computed over an injective, length-prefixed
encoding, so binding reduces to collision resistance. We assume that
\(\mathit{cm}_e\) is hiding by modeling SHA-256 as a random oracle and
\(r\) as unpredictable.
SD-JWT VC is a VC format based on Selective Disclosure for JWTs
(SD-JWT), in which the signature covers only the hash of each
selectively disclosable field~\cite{SDJWT,SDJWTVC}. With
SD-JWT VC, the holder can present the values behind the hashes only for
the fields it discloses. The certificate of the prototype carries each
element of the claim and gathers \(\mathit{cm}_c\), \(\mathit{cm}_e\),
and \(\pi\) into one selectively disclosable field,
\texttt{validation\_proof}. This lets the holder present the certificate
as an ordinary SD-JWT VC without the validation proof to a validator
that does not need to confirm that the evaluation holds. In the full
presentation, the validator receives the disclosure of
\texttt{validation\_proof} and performs the four checks. In the minimal
presentation, the validation proof is withheld, and the certificate is
an ordinary SD-JWT VC for a validator unaware of the proposed scheme.
\subsubsection{Verification}\label{sec:implementation:verification}
In Check 1, the validator verifies the signature on the certificate with
the public key that corresponds to the certifier identifier \texttt{iss}
in the certificate. In Check 2, before building the obtained source, the
validator confirms that the harness matches the one the proposed scheme
defines and that the criteria and build settings follow the constraints
the harness defines. The validator of the prototype confirms these
constraints mechanically by inspecting the source and the build
settings. The criteria must not contain unsafe code or inline assembly
or run code at build time, and may depend directly only on libraries the
harness lists. These constraints keep the criteria from terminating the
program normally without returning to the harness. Corresponding to the
premise of implementation correctness in
Sec.~\ref{sec:security:assumptions}, we assume that a program that
passes this confirmation decides \(\mathcal{R}\). After confirming the
construction, the validator recomputes \(\mathit{cm}_c\) from the
published proof-system settings and the executable binary, which the
validator built from the source and build settings. The validator then
checks that the recomputed value matches the value in the certificate.
In Check 3, the validator derives the verification key
\(\mathit{vk}(\mathit{crit}_0)\) from the executable binary and the
proof-system settings used in Check 2 and verifies \(\pi\) under it. The
proof binds the termination state of the execution as a public output.
Since Jolt can prove aborted executions, Check 3 verifies \(\pi\) with
this state fixed to normal termination. In Check 4, the validator
matches \texttt{iss}, \texttt{policy\_id}, and the criteria identified
in Check 2 with those determined in the prior judgments.
\subsubsection{Assumptions on Jolt}\label{sec:implementation:jolt}
We implemented the prototype assuming that Jolt has the following three
properties.
\begin{itemize}
\tightlist
\item
  \textbf{Knowledge soundness}: a proof that passes verification in
  Check 3 means that the program of \(\mathit{crit}_0\) ran to normal
  termination on the public input the proof binds. In Check 2, the
  validator of the prototype confirms that the memory layout matches the
  values the harness defines. We assume that knowledge soundness holds
  whatever value the certifier publishes as the upper bound on the trace
  length.
\item
  \textbf{Zero knowledge}: we assume Jolt's BlindFold provides zero
  knowledge~\cite{blindfold,vega}. However, a proof in
  the Jolt revision we use carries the trace length and memory size,
  each rounded up to a power of two. The prototype therefore provides
  zero knowledge, and satisfies R-7 as discussed in
  Sec.~\ref{sec:security:requirements}, only up to these two values.
\item
  \textbf{Public parameters}: the validator generates Dory's public
  parameters itself from the public seed named by a label in the
  proof-system settings committed in \(\mathit{cm}_c\). We assume that
  the premise of a transparent proof system in
  Sec.~\ref{sec:security:assumptions} holds for whatever value the
  certifier publishes as the seed label.
\end{itemize}
The assumptions placed in this subsection are the conditions for the
cryptographic assumptions and the soundness premises to hold in the
prototype, and the guarantee of the prototype also rests on them.
\subsection{Negative Tests}\label{sec:implementation:tests}
To confirm how the prototype behaves under the threats, we ran negative
tests with certificates corresponding to the threats in
Sec.~\ref{sec:problem:threats}.
In the prototype, Threat-1 is the case where the certifier issues a
certificate whose \(\pi\) was generated with a program other than the
published criteria program. In the tests, we generated \(\pi\) with a
program that skips the evaluation. A certificate carrying this \(\pi\)
with the \(\mathit{cm}_c\) of the published criteria program was
rejected in Check 3, because the verification key does not correspond to
\(\pi\). A certificate whose \(\mathit{cm}_c\) was replaced with that of
this program, or with one computed under proof-system settings other
than the published ones, was rejected in Check 2, because it does not
match the value the validator recomputes. In addition, a harness other
than the one the proposed scheme defines, criteria that violate the
constraints the harness defines, and build settings that select a
configuration skipping the evaluation were all rejected in Check 2
before building.
Threat-2 is the case where the certificate carries a \(\pi\) generated
for inputs that do not correspond to the claim and \(\mathit{cm}_e\) in
the certificate. In the tests, we tried a \(\pi\) for another claim, a
\(\pi\) for other evidence, a validation proof moved from a certificate
of another subject, and a swapped \(\mathit{cm}_e\). All were rejected
in Check 3, because the public input that the validator assembles from
the certificate does not correspond to \(\pi\). A validation proof moved
to a certificate of another certifier or another policy was rejected in
Check 3 for the same reason. A certificate that keeps the certifier
identifier but is signed with another key was rejected in Check 1.
Threat-3 is the case where the certifier issues a certificate for inputs
on which the evaluation does not hold. On such inputs, the program does
not terminate normally, so the certifier could not generate a proof of a
normally terminated execution. Check 3 rejected a certificate carrying a
proof of an aborted execution, because this check fixes the termination
state to normal termination. Check 3 also rejected a certificate with an
altered \(\pi\).
Thus, the prototype works as described in
Sec.~\ref{sec:design:procedure}.
\section{Performance Evaluation}\label{sec:evaluation}
In this section, we evaluate the performance of the proposed scheme
based on the prototype. To expose the overhead the proposed scheme adds,
we compare certificate size, issuance time, and verification time in the
following four cases.
\begin{description}
\tightlist
\item[B0]
A plain certificate without a validation proof.
\item[B1]
The naive approach, which embeds the evidence in the certificate for the
validator to re-run the criteria.
\item[P-full]
The full presentation of a certificate under the proposed scheme,
disclosing \texttt{validation\_proof}.
\item[P-min]
The minimal presentation of a certificate under the proposed scheme,
withholding \texttt{validation\_proof}.
\end{description}
The four cases differ in whether and how they provide the validator with
the grounds for confirming that the evaluation holds. B0 and B1 are
baselines without the proposed scheme, and P-full and P-min are the two
presentations of a certificate under the proposed scheme. With B0 and
P-min, the validator cannot confirm that the evaluation holds. We
measure B0 as the reference for comparison and P-min to confirm backward
compatibility.
\subsection{Experiment Design}\label{sec:evaluation:design}
In this subsection, we describe the experiment design: the metrics, the
comparison with the baselines, the dependence on the number of evidence
items, and the measurement environment.
The metrics are certificate size, issuance time, and verification time.
The certificates in all four cases are SD-JWT VCs. The validator
verifies only the signature for B0 and P-min, also verifies the
signatures on the evidence and re-runs the criteria for B1, and performs
Checks 1 to 4 for P-full. The validator confirms the construction,
builds the executable binary, and derives the verification key once per
criteria program, and generates the public parameters once per seed,
keeping the results. With these kept, verification time per certificate
consists of Checks 1 to 3 and the matching against the prior judgments
in Check 4. For B0 and B1, the issuance procedure consists of signing
the certificate, and for the proposed scheme, it also includes
generating \(\pi\).
The first measurement is a comparison with the baselines across criteria
D1 to D4. This comparison exposes the overhead of adoption as the
difference between P-min and B0, and the overhead of keeping the
evidence confidential as the difference between P-full and B1. For each
of the criteria, we use as the input a set of evidence that assumes one
mortgage application. We call this set the ``typical profile.'' The
typical profile consists of one income credential at D1, to which D2
adds two debts, D3 one employment credential, and D4 one credit report.
The number of evidence items is therefore 1, 3, 4, and 5 for D1 to D4.
The second measurement examines the dependence on the number of evidence
items. In this measurement, we vary the number of debts at D4 from 0 to
10, so that the number of evidence items ranges from 3 to 13. As stated
in Sec.~\ref{sec:implementation:jolt}, the proof carries the trace
length and the memory size, each rounded up to a power of two. Of the
two, we consider the trace length, since it can vary with the number of
evidence items. Therefore, the validator may learn about the item count
from certificate size and verification time. To hide it, we implemented
padded criteria that, after the evaluation, repeat the processing of one
item up to a total of 15 items and reject more than 15. We measure the
padded criteria at D4 over the same 3 to 13 items and for the typical
profile, whose result we denote as D4-pad.
We used a single Apple M5 Max machine with an 18-core CPU and 64 GiB of
memory. Issuance and verification times are medians of 10 issuance runs
and 100 verification runs. The measurement variation is small: the
interquartile range is within 0.1 s for issuance time under the proposed
scheme, within 2.2 ms for P-full verification time, and within 0.01 ms
for P-min and B0 verification times. We do not compare our results with
the measurements in our conference paper because the criteria in the
conference paper did not include verification of the signatures on the
evidence, and both its proof system and implementation language differ.
\subsection{Comparison with Baselines}\label{sec:evaluation:comparison}
Table~\ref{table:size} lists certificate size per
criteria program for the typical profile.
Table~\ref{table:time} lists issuance time and
verification time in the same way. We discuss, in order, the overhead of
adoption, the overhead of keeping the evidence confidential, and
issuance time.
\begin{table}[t]
  \caption{Certificate Size for the Typical Profile: Items is the number of evidence items, Trace is the trace length rounded up to a power of two, and -- means not applicable}
  \label{table:size}
  \centering
  \footnotesize
  \setlength{\tabcolsep}{4pt}
  \begin{tabular}{lrrrrrr}
  \hline
  & & & \multicolumn{4}{c}{Certificate size [bytes]} \\
  Criteria & Items & Trace & P-full & P-min & B0 & B1 \\
  \hline
  D1 & 1 & $2^{20}$ & 152,950 & 595 & 497 & 1,031 \\
  D2 & 3 & $2^{21}$ & 158,272 & 595 & 497 & 1,957 \\
  D3 & 4 & $2^{22}$ & 158,987 & 595 & 497 & 2,434 \\
  D4 & 5 & $2^{22}$ & 158,987 & 595 & 497 & 2,895 \\
  D4-pad & 5 & $2^{23}$ & 164,427 & 595 & -- & -- \\
  \hline
  \end{tabular}
\end{table}
\begin{table}[t]
  \caption{Issuance Time and Verification Time for the Typical Profile: P is the issuance time of the proposed scheme, common to P-full and P-min, and -- means not applicable}
  \label{table:time}
  \centering
  \footnotesize
  \setlength{\tabcolsep}{3pt}
  \begin{tabular}{lrrrrrrr}
  \hline
  & \multicolumn{3}{c}{Issuance} & \multicolumn{4}{c}{Verification [ms]} \\
  Criteria & P [s] & B0 [ms] & B1 [ms] & P-full & P-min & B0 & B1 \\
  \hline
  D1 & 4.9 & 0.079 & 0.081 & 165.8 & 0.145 & 0.124 & 0.256 \\
  D2 & 6.9 & 0.079 & 0.083 & 172.1 & 0.145 & 0.125 & 0.508 \\
  D3 & 10.0 & 0.078 & 0.084 & 172.7 & 0.144 & 0.124 & 0.638 \\
  D4 & 10.5 & 0.079 & 0.086 & 173.6 & 0.143 & 0.124 & 0.765 \\
  D4-pad & 16.9 & -- & -- & 181.6 & 0.143 & -- & -- \\
  \hline
  \end{tabular}
\end{table}
The overhead of adopting the proposed scheme is the difference between
P-min and B0. In terms of certificate size, B0 is 497 bytes, and P-min
is 98 bytes larger than B0 for each of D1 to D4. This is because P-min
contains the hash of \texttt{validation\_proof}. In terms of
verification time, B0 takes about 0.12 ms, and P-min takes about 0.02 ms
longer than B0 for each of D1 to D4. Thus, a validator that does not
require the validation proof can process a certificate under the
proposed scheme at nearly the same size and verification time as an
ordinary SD-JWT VC.
The overhead of keeping the evidence confidential is the difference
between P-full and B1. In certificate size, B1 bundles the evidence and
grows from 1.0 to 2.9 kB from D1 to D4. P-full is 153 to 159 kB for D1
to D4, about 55 to 150 times B1, and 164 kB for D4-pad. Most of the size
of P-full is \(\pi\), encoded in base64url for embedding into the SD-JWT
VC. In terms of verification time, B1 takes 0.26 to 0.77 ms, growing
with the criteria it re-runs and the number of signatures on the
evidence that the criteria verify. P-full takes 166 to 182 ms per
certificate for D1 to D4-pad. For D1 to D4, this is more than two orders
of magnitude higher than B1. Nearly all of the verification time of
P-full is spent in Check 3. In return for this overhead, the validator
needs no evidence with P-full.
The verification time in Table~\ref{table:time} excludes
the work the validator does once per criteria program and once per seed.
Building the executable binary takes about 1.4 to 1.6 s. Deriving the
2.4 to 2.5 MB verification key takes about 2.9 to 3.0 s, and generating
3.4 MB of public parameters takes about 6.3 s.
In terms of issuance time, B0 and B1 take under 0.1 ms. In contrast,
issuance by the certifier under the proposed scheme takes 4.9 to
\mbox{10.5 s} for the typical profile at D1 to D4, nearly all of it in
proof generation. The verification of the signatures on the evidence
accounts for about 90\% of the trace length of the criteria program at
every measured point. Issuance takes seconds, but it occurs once per
certificate and would be small compared with the time the loan
underwriting itself takes in the use case.
\subsection{Dependence on the Number of Evidence
Items}\label{sec:evaluation:sweep}
\begin{figure*}[t]
\centering
\pandocbounded{\includegraphics[width=\linewidth,keepaspectratio,alt={(a) Certificate size, (b) issuance time under the proposed scheme, and (c) verification time against the number of evidence items at D4. B0 and P-min nearly overlap. In (a) and (c), P-full changes with the bin of the trace length, and padded P-full falls in the same bin for 3 to 13 items. The values in (b) are common to P-full and P-min.}]{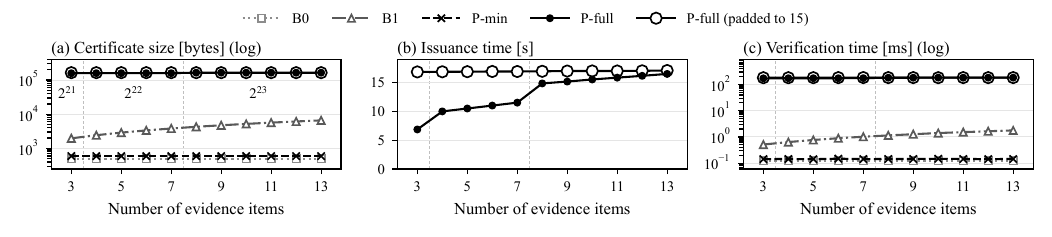}}
\caption{(a) Certificate size, (b) issuance time under the proposed
scheme, and (c) verification time against the number of evidence items
at D4. B0 and P-min nearly overlap. In (a) and (c), P-full changes with
the bin of the trace length, and padded P-full falls in the same bin for
3 to 13 items. The values in (b) are common to P-full and
P-min.}\label{fig:wide:evaluation}
\end{figure*}

Fig.~\ref{fig:wide:evaluation} shows how the three metrics change with
the item count at D4. In terms of certificate size, B1 grows with the
item count because the bundled evidence grows proportionally. In
contrast, Jolt rounds the trace length up to a power of two when
proving, so the size of P-full depends on the rounded value, which we
call the bin of the trace length. In the measurement, 3 items fell in
\(2^{21}\), 4 to 7 in \(2^{22}\), and 8 to 13 in \(2^{23}\), and the
size of P-full was identical within a bin. With padding, 3 to 13 items
all fall in the \(2^{23}\) bin and yield one certificate size.
In terms of issuance time, the proposed scheme took 6.9 to \mbox{16.5 s}
in this measurement. Since signature verification dominates the trace
length of the program, the trace length is nearly proportional to the
item count. Issuance time, in contrast, increases in steps when the
trace-length bin rises and grows slowly within a bin. The overhead of
padding falls mainly on issuance, where padded P-full takes 16.9 to 17.1
s for any of 3 to 13 items.
In terms of verification time, B1 also grows with the item count, since
the number of signature verifications grows proportionally. In the
measurement, the verification time of P-full also increased with the bin
of the trace length, and the difference across counts within a bin was
comparable to the measurement variation. The verification time of padded
P-full differs from that of unpadded P-full by at most 1.5\% in the
\(2^{23}\) bin. For counts below that bin, padding raises size and
verification time to the values of that bin. Under the zero-knowledge
assumption of Sec.~\ref{sec:implementation:jolt}, what the validator can
infer about the item count from the trace length that a P-full proof
carries is only the bin of the trace length, and with padding only that
the count is at most 15. The measured sizes and verification times do
not contradict this.
\section{Discussion}\label{sec:discussion}
In this section, we discuss the limitations of the proposed scheme and
future work toward deployment.
\subsection{Limitations}\label{sec:discussion:limitations}
Under the soundness premises, the proposed scheme guarantees that the
evaluation holds for the identified criteria and the committed evidence.
In this subsection, we state the boundary of this guarantee in three
points.
First, whether the criteria themselves are appropriate is outside the
scope of this paper. For example, the criteria of the prototype check
debts, but D2 sums only the committed debts. Therefore, the proposed
scheme does not detect that a claimant or a corrupted certifier omits
evidence of a debt unfavorable to the underwriting decision. The design
of the criteria thus determines what the evidence is checked for. In its
prior judgments, the validator confirms what the criteria check,
including the evidence-issuer allowlist, and judges whether to accept
them. However, when the policy itself is not available to the validator,
it cannot compare the criteria with the policy, and it has no basis
other than trust in the certifier for accepting the criteria
formalization.
Second, the proposed scheme guarantees only that the evaluation holds
for the claim in the certificate. Therefore, the validity period,
revocation, and holder binding of the certificate itself are not covered
by the criteria and the validator must check them separately. Likewise,
issuing several certificates on the same evidence or duplicates to the
same claimant does not change whether the evaluation holds for each
certificate. Therefore, the proposed scheme neither detects nor prevents
such issuance. The certifier's policy determines whether such issuance
is allowed.
Third, zero knowledge does not hide that the evaluation holds, so the
validator learns whatever can be deduced from this fact. For example,
when the criteria include an evidence-issuer allowlist, as in the
prototype, \(\pi\) tells the validator that an evidence issuer in the
allowlist has issued each evidence item. Therefore, the criteria must be
designed according to each use case so that what they imply stays within
what may be disclosed.
\subsection{Future Work toward
Deployment}\label{sec:discussion:deployment}
In this subsection, we outline future work to deploy and operate the
proposed scheme. First, the proposed scheme needs to be integrated into
standard issuance and presentation protocols. OpenID for Verifiable
Credential Issuance (OID4VCI) and OpenID for Verifiable Presentations
(OID4VP) are the protocols for issuing and presenting digital
certificates~\cite{oid4vci,oid4vp}. In the proposed
scheme, the claimant presents the evidence to the certifier, the
certifier issues the certificate with a validation proof, and the
claimant then presents it to the validator. We therefore need to confirm
whether a certificate with a validation proof can be issued and
presented with OID4VCI and OID4VP. In particular, we need to confirm
whether a full presentation, which includes \(\pi\) and is 153 to 164
kB, fits the flow of each protocol. We will also need to consider a
proof system with smaller proofs.
Second, criteria for real use cases need to be designed, and an
ecosystem that recognizes them needs to be formed. As for the design,
since the validator obtains the source of the criteria program, the
certifier discloses underwriting guidelines such as the DTI limit and
the rules for counting debts. The disclosure of the criteria will
therefore have to be weighed against the verifiability of certificate
issuance for each use case. For the ecosystem, instead of each validator
accepting criteria alone, an industry body or supervisory authority
could publish a list of the criteria it recognizes for validators to
consult. Such a list would do for criteria what the trusted lists of the
European Digital Identity (EUDI) framework do for certificate
issuers~\cite{eidas2}. An ecosystem that uses
certificates under the proposed scheme still needs to be designed with
reference to such frameworks.
\section{Related Work}\label{sec:related}
In this section, we describe related work and its relation to the
proposed scheme, in the order of transparency and audit of certificate
issuance, execution provenance and attestation, selective disclosure of
certificates, and verifiable computation.
Certificate Transparency and third-party audits reinforce trust in the
certifier by logging the certifier's issuance or checking it
retrospectively~\cite{ct,cabf}. As
Sec.~\ref{sec:problem:existing} describes, they check issuance by
sampling or detect irregular issuance through logs, and they do not
confirm that the evaluation that the issuance presupposes holds. The
proposed scheme does not replace them; it complements them by making the
evaluation verifiable for each certificate.
For software supply chains, signing and publishing a record of a
specific process has been discussed~\cite{intoto,slsa}.
Even if this is applied to the execution of the criteria, the content of
the record depends on trust in the entity that presents it. In a trusted
execution environment (TEE), the hardware signs the executed program,
its inputs, and the result~\cite{TEESurvey}. If the
criteria run inside a TEE, the validator can confirm that the evaluation
holds, and the evidence stays inside the TEE. However, both the
confirmation and the confidentiality depend on trust in the hardware
vendor's design and key management. With the proposed scheme, the
confirmation rests instead on the cryptographic assumptions, the
validator's own checks, and the soundness premises. The confidentiality
rests on hiding and zero knowledge, and holds for certificates issued
according to the procedure of Sec.~\ref{sec:design:procedure}.
Methods exist for the holder to selectively disclose the claims in the
certificates it holds, using zero-knowledge proofs and similar
techniques~\cite{CL01,zkcreds,zkLogin,vega}.
Delignat-Lavaud et al.~proposed running X.509 certificate validation on
the holder's side and showing the result alongside a
proof~\cite{cinderella}. These methods rely on the
claims having been validated at issuance and address the holder's
privacy in presentation. Therefore, whether the certifier's validation
took place is outside their scope. In this paper, we focus on letting
the validator verify that the evaluation holds, and these methods and
the proposed scheme are complementary. A claimant could instead present
a zero-knowledge proof directly from the evidence, but such a
construction has no entity that bears the policy adoption and the
discretionary judgment.
The problem of delegating a computation to an untrusted entity and
verifying the result has been studied as verifiable
computation~\cite{pinocchio}. Kroll et al.'s accountable
algorithms prove that a committed algorithm was applied to committed
inputs, and commit-and-prove SNARKs prove statements about committed
values~\cite{Kroll2017,legosnark}. Following this line,
we apply verifiable computation to certificate issuance and identify the
part of the certifier's validation that can be delegated to computation.
\section{Conclusion}\label{sec:conclusion}
In this paper, we decomposed the proposition that the validator trusts
about the certifier in certificate issuance, and proposed a scheme that
subjects the part that can be decided deterministically to
per-certificate verification. First, we defined the criteria as a
computer-executable description of a part of the policy on certificate
issuance expressible as deterministic predicates. With this definition,
we decomposed the proposition into policy adoption, criteria
formalization, criteria evaluation, and discretionary judgment. From the
threats to the criteria evaluation and the limitations of existing
schemes, we derived seven requirements.
On this basis, we designed a scheme that embeds two components in the
certificate: commitments to the criteria and to the evidence, and a
zkVM-based zero-knowledge proof that the evaluation of the claim and the
evidence under the criteria has yielded true. Under the soundness
premises, a corrupted certifier cannot produce a certificate that passes
verification unless the evaluation of the claim and the committed
evidence under the identified criteria yields true. We analyzed how the
requirements are satisfied and the scope of the validator's trust, and
showed that the proposed scheme removes the criteria evaluation from the
propositions the validator trusts.
We also implemented a prototype on Jolt and SD-JWT VC and evaluated it
through negative tests and measurements. In the negative tests, we
confirmed that the designed checks reject certificates corresponding to
each threat. In the measurements, a presentation without the validation
proof was verified at nearly the same size and time as an ordinary
SD-JWT VC. A presentation with the validation proof was 153 to 164 kB,
and the validator verified it in 166 to 182 ms per certificate without
receiving the evidence. Future work includes integrating the proposed
scheme into standard protocols such as OID4VCI and OID4VP, designing
criteria for real use cases, and building an ecosystem that recognizes
them.
 
\appendices
\section{Formal Derivation}\label{sec:appendix}
In this appendix, we describe the decomposition of
Sec.~\ref{sec:problem:elements} and the discussion of
Sec.~\ref{sec:security} in predicates, as the inference by which a
validator comes to regard a claim as valid. Every derivation below is
the inference of a specific validator \(V\). We write \(C\) for the
certifier, \(\mathit{pol}\) for the certifier's policy, and
\(\mathit{pol}_V\) for the validator's policy, and free variables in a
formula are universally quantified.
\subsection{Predicates and Decomposition}\label{sec:appendix:predicates}
We first define the following predicates.
\begin{description}
\tightlist
\item[\(\mathrm{Adopts}(S, \mathit{pol})\)]
The entity \(S\) adopts \(\mathit{pol}\).
\item[\(\mathrm{Valid}(S, \mathit{claim})\)]
\(\mathit{claim}\) is valid for \(S\).
\item[\(\mathrm{Validated}(S, \mathit{pol}, \mathit{claim}, \mathit{evid})\)]
\(S\) has validated \(\mathit{claim}\) according to \(\mathit{pol}\)
based on \(\mathit{evid}\).
\item[\(\mathrm{Issued}(C, \mathit{cert})\)]
\(C\) has issued the certificate \(\mathit{cert}\).
\item[\(\mathrm{Uses}(\mathit{pol}_V, C, \mathit{pol})\)]
\(\mathit{pol}_V\) provides for using the certificates that \(C\) issues
according to \(\mathit{pol}\).
\item[\(\mathrm{Derives}(\mathit{crit}, \mathit{pol})\)]
\(\mathit{crit}\) faithfully formalize a part of \(\mathit{pol}\)
expressible as deterministic predicates.
\item[\(\mathrm{Eval}(\mathit{crit}, \mathit{claim}, \mathit{evid})\)]
The evaluation of \(\mathit{claim}\) and \(\mathit{evid}\) under
\(\mathit{crit}\) yields true.
\item[\(\mathrm{Judged}(S, \mathit{pol}, \mathit{crit}, \mathit{claim}, \mathit{evid})\)]
\(S\) has judged affirmatively, based on \(\mathit{evid}\) and possibly
other material, the part of \(\mathit{pol}\) that is not covered by
\(\mathit{crit}\).
\end{description}
The predicates \(\mathrm{Adopts}\), \(\mathrm{Derives}\),
\(\mathrm{Eval}\), and \(\mathrm{Judged}\) correspond to policy
adoption, criteria formalization, criteria evaluation, and discretionary
judgment. With these predicates, the certifier's validation can be
expressed as follows. \[
\begin{aligned}
& \mathrm{Validated}(C, \mathit{pol}, \mathit{claim}, \mathit{evid}) \equiv \\
& \quad \exists \mathit{crit}\, [\, \mathrm{Derives}(\mathit{crit}, \mathit{pol}) \\
& \qquad \land \mathrm{Eval}(\mathit{crit}, \mathit{claim}, \mathit{evid}) \\
& \qquad \land \mathrm{Judged}(C, \mathit{pol}, \mathit{crit}, \mathit{claim}, \mathit{evid}) \,]
\end{aligned}
\] We take the certificate model as Axiom 1.
\begin{description}
\tightlist
\item[Axiom 1 (Certificate Model)]
When the certifier has validated the claim according to the policy and
adopts that policy, and the validator's policy provides for using that
certifier's certificates, the claim is valid for the validator.
\[
\begin{aligned}
& \mathrm{Validated}(C, \mathit{pol}, \mathit{claim}, \mathit{evid}) \land \mathrm{Adopts}(C, \mathit{pol}) \\
& \quad \land \mathrm{Uses}(\mathit{pol}_V, C, \mathit{pol}) \land \mathrm{Adopts}(V, \mathit{pol}_V) \\
& \qquad \rightarrow \mathrm{Valid}(V, \mathit{claim})
\end{aligned}
\]
\end{description}
The validator itself sets \(\mathrm{Uses}\) and
\(\mathrm{Adopts}(V, \mathit{pol}_V)\), so they cannot be false.
\subsection{Assumptions and Accepted
Propositions}\label{sec:appendix:acceptance}
We write the passing of a verification as a predicate beginning with
Verify. The predicate \(\mathrm{VerifySig}(C, \mathit{cert})\) states
that the signature on \(\mathit{cert}\) passes verification with the key
of \(C\), and \(\mathrm{VerifyCommit}(\mathit{cm}, m)\) states that the
verification of opening \(\mathit{cm}\) with the value \(m\) passes.
Likewise, \(\mathrm{VerifyProof}(\pi, \mathit{vk}, x)\) states that
\(\pi\) passes verification under \(\mathit{vk}\) and the public input
\(x\), and \(\mathrm{Commit}(\mathit{cm}, m)\) states that the value to
which \(\mathit{cm}\) is uniquely opened is \(m\). This appendix omits
the random value \(r\) that opens \(\mathit{cm}_e\) and writes
\(\mathrm{VerifyCommit}(\mathit{cm}_e, \mathit{evid})\). We idealize the
first three cryptographic assumptions of
Sec.~\ref{sec:security:assumptions} as absolute implications from a
passing verification to a predicate, and call them Assumptions 1 to 3.
\[
\begin{aligned}
& \text{Assumption 1:}\ \ \mathrm{VerifySig}(C, \mathit{cert}) \rightarrow \mathrm{Issued}(C, \mathit{cert}) \\
& \text{Assumption 2:}\ \ \mathrm{VerifyCommit}(\mathit{cm}, m) \rightarrow \mathrm{Commit}(\mathit{cm}, m) \\
& \text{Assumption 3:}\ \ \mathrm{VerifyProof}(\pi, \mathit{vk}, x) \rightarrow \exists w\, \mathcal{R}(x, w)
\end{aligned}
\] Here, \(\mathcal{R}\) is the relation decided by the program that
\(\mathit{vk}\) identifies. As Sec.~\ref{sec:security:assumptions}
states, the prover holds such a \(w\), and the formula keeps only its
existence.
In contrast, the validator cannot confirm by computation what holds on
the certifier's side. In this appendix, an ``Acceptance'' is a
proposition that the validator cannot confirm by computation and places,
on the basis of trust, as a premise of the inference. An Acceptance can
be false, and even if it is false, the validator derives its conclusion
without detecting this. For a certificate without the validation proof,
\(\mathrm{cert}(C, \mathit{claim}, \mathit{pol})\), the validator places
Acceptance 1. \[
\begin{aligned}
& \text{Acceptance 1:}\ \ \mathrm{Issued}(C, \mathrm{cert}(C, \mathit{claim}, \mathit{pol})) \rightarrow \mathrm{Adopts}(C, \mathit{pol}) \\
& \qquad \land \exists \mathit{evid}\, \mathrm{Validated}(C, \mathit{pol}, \mathit{claim}, \mathit{evid})
\end{aligned}
\] Expanding \(\mathrm{Validated}\) shows that placing Acceptance 1
amounts to placing \(\mathrm{Adopts}\), \(\mathrm{Derives}\),
\(\mathrm{Eval}\), and \(\mathrm{Judged}\) together. With a certificate
\(\mathit{cert}' = \mathrm{cert}(C, \mathit{claim}, \mathit{pol}, \langle \mathit{cm}_c, \mathit{cm}_e, \pi \rangle)\)
of the proposed scheme, the validator places Acceptances 2 to 4
individually in its prior judgments, in place of Acceptance 1. \[
\begin{aligned}
& \text{Acceptance 2:}\ \ \mathrm{Issued}(C, \mathit{cert}') \rightarrow \mathrm{Adopts}(C, \mathit{pol}) \\
& \text{Acceptance 3:}\ \ \mathrm{Derives}(\mathit{crit}_0, \mathit{pol}) \\
& \text{Acceptance 4:}\ \ \mathrm{Issued}(C, \mathit{cert}') \land \mathrm{Commit}(\mathit{cm}_c, \mathit{crit}) \\
& \qquad \land \mathrm{Commit}(\mathit{cm}_e, \mathit{evid}) \land \mathrm{Eval}(\mathit{crit}, \mathit{claim}, \mathit{evid}) \\
& \qquad \rightarrow \mathrm{Judged}(C, \mathit{pol}, \mathit{crit}, \mathit{claim}, \mathit{evid})
\end{aligned}
\] The validator places Acceptances 2 and 4 per pair of certifier and
policy and Acceptance 3 per pair of criteria and policy. No Acceptance
has \(\mathrm{Eval}\) as its consequent.
\subsection{Derivation of Valid}\label{sec:appendix:derivation}
Through Checks 1 to 3, the validator confirms that
\(\mathrm{VerifySig}(C, \mathit{cert}')\),
\(\mathrm{VerifyCommit}(\mathit{cm}_c, \allowbreak \mathit{crit}_0)\),
and
\(\mathrm{VerifyProof}(\pi, \allowbreak \mathit{vk}(\mathit{crit}_0), \allowbreak x)\)
hold. Here \(\mathit{crit}_0\) is the criteria the validator obtained
from the certifier's identifier in the certificate. The proposed scheme
derives \(\mathrm{Valid}\) as follows.
\begin{enumerate}
\def\labelenumi{\arabic{enumi}.}
\tightlist
\item
  Check 1 and Assumption 1 yield \(\mathrm{Issued}(C, \mathit{cert}')\).
\item
  Check 2 and Assumption 2 yield
  \(\mathrm{Commit}(\mathit{cm}_c, \mathit{crit}_0)\).
\item
  By Check 3, Assumption 3, the construction confirmed in Check 2, and
  the definition of \(\mathcal{R}\) in Sec.~\ref{sec:design:relation},
  there is evidence \(\mathit{evid}_1\), held by the prover, with
  \(\mathrm{VerifyCommit}(\mathit{cm}_e, \mathit{evid}_1) \land \mathrm{Eval}(\mathit{crit}_0, \mathit{claim}, \mathit{evid}_1)\).
  Assumption 2 yields
  \(\mathrm{Commit}(\mathit{cm}_e, \mathit{evid}_1)\).
\item
  Applying Acceptance 2 to 1 yields
  \(\mathrm{Adopts}(C, \mathit{pol})\).
\item
  Applying Acceptance 4 to 1, 2, and 3 yields
  \(\mathrm{Judged}(C, \mathit{pol}, \mathit{crit}_0, \mathit{claim}, \mathit{evid}_1)\).
\item
  Acceptance 3 yields
  \(\mathrm{Derives}(\mathit{crit}_0, \mathit{pol})\), and together with
  3 and 5 we obtain
  \(\mathrm{Validated}(C, \mathit{pol}, \mathit{claim}, \mathit{evid}_1)\).
\item
  Check 4 yields \(\mathrm{Uses}(\mathit{pol}_V, C, \mathit{pol})\), and
  from 4, 6, and Axiom 1 we obtain
  \(\mathrm{Valid}(V, \mathit{claim})\).
\end{enumerate}
Steps 1 to 3 use no Acceptance and rest on the soundness premises of
Sec.~\ref{sec:security:assumptions}. Hence, under the soundness
premises, the validator obtains
\(\mathrm{Commit}(\mathit{cm}_e, \mathit{evid}_1) \land \mathrm{Eval}(\mathit{crit}_0, \mathit{claim}, \mathit{evid}_1)\)
without any Acceptance, which is the conclusion stated in
Sec.~\ref{sec:security:requirements}. A corrupted certifier can make the
Acceptances the validator placed false, but it cannot make Assumptions 1
to 3 or the validator's own policy false. That is, \(\mathrm{Eval}\) is
derived from the observations by the Assumptions, and only
\(\mathrm{Adopts}\), \(\mathrm{Derives}\), and \(\mathrm{Judged}\) pass
through Acceptances.
 
\section*{Acknowledgment}
The authors used Anthropic's Claude models (Opus 5.5, Fable 5.1, and Fable 5.2) to assist in implementing the prototype and in drafting, translating, and revising this paper. The authors reviewed all AI-assisted material and take full responsibility for the paper.
 
\bibliographystyle{IEEEtran}
\bibliography{mybibtex}
\begin{IEEEbiography}[{\includegraphics[width=1in,height=1.25in,clip,keepaspectratio]{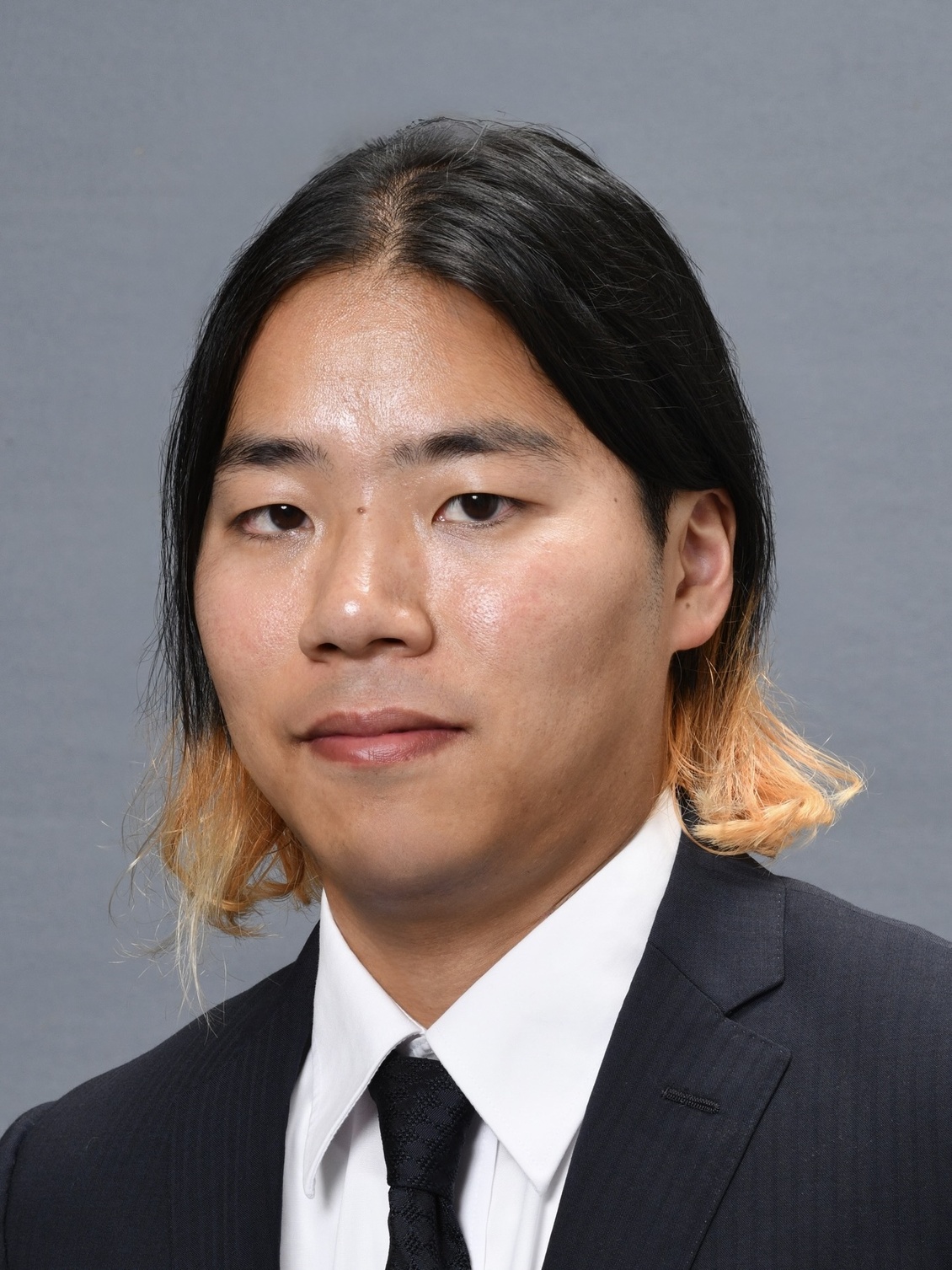}}]{Ryosuke Abe}
~received the B.A. degree in policy management and the M.M.G. and Ph.D. degrees in media and governance from Keio University, Kanagawa, Japan, in 2017, 2019, and 2025, respectively. He is currently an Assistant Professor with the Center for Information Infrastructure, Japan Advanced Institute of Science and Technology, and a Project Assistant Professor with the Global Research Institute, Keio University. His research interests include digital certificates and blockchain. He is a member of ACM and IPSJ and has served on the WIDE Project Board since 2022.
\end{IEEEbiography}
\begin{IEEEbiography}[{\includegraphics[width=1in,height=1.25in,clip,keepaspectratio]{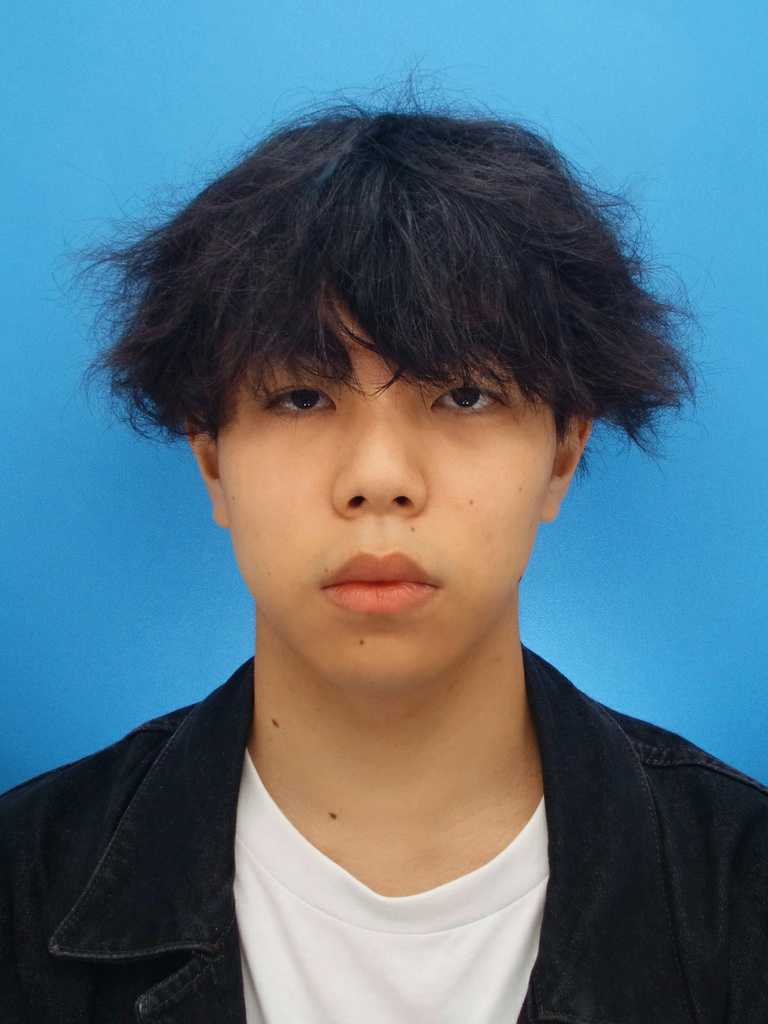}}]{Rintaro Inagaki}
~is a student in the Faculty of Environment and Information
Studies at Keio University.
He is engaged in research on the design of protocols using cryptographic technologies
such as zero-knowledge proofs, and on improving the reliability of AI agents using trusted execution environments.
He is a member of the WIDE Project Delight Working Group.
\end{IEEEbiography}
\begin{IEEEbiography}[{\includegraphics[width=1in,height=1.25in,clip,keepaspectratio]{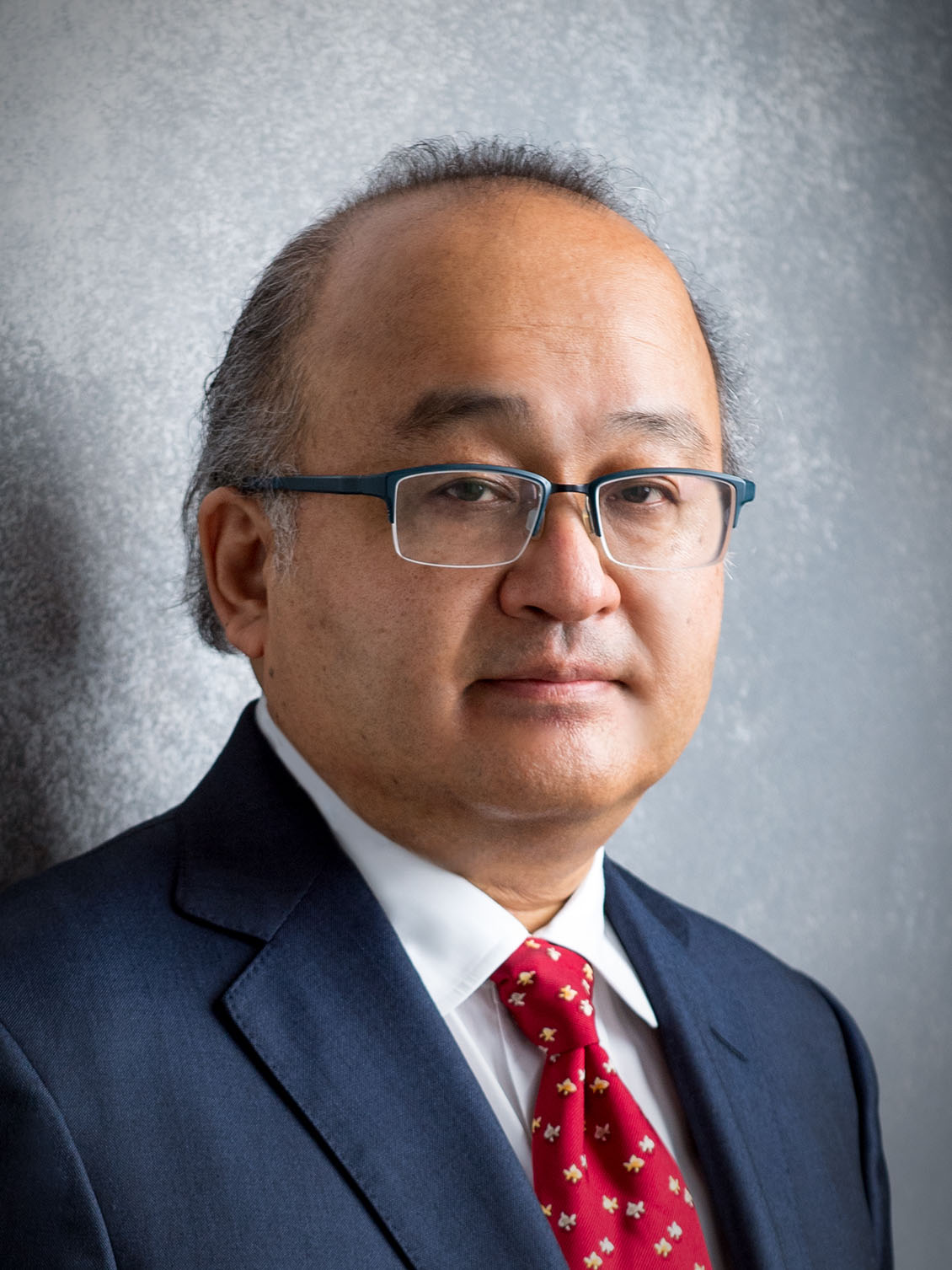}}]{Shigeya Suzuki}
~(Member, IEEE) received the Ph.D. degree from the Graduate School of Media and Governance, Keio University, where he is currently a Project Professor with the Keio Global Research Institute. His research interests include computer networks, distributed systems, and software development. He participates in the W3C Decentralized Identifier and Verifiable Credentials Working Groups, is a Principal Architect of the Originator Profile Technology, and serves on the board of the WIDE Project. He is a member of ACM, IACR, and IPSJ.
\end{IEEEbiography}
\vspace*{0pt plus 1fill}
\end{document}